%% file: main.tex
\pdfoutput=1
\documentclass[sigconf,nonacm]{acmart}
\AtBeginDocument{%
  }

\input{Meta/commands}

\begin{document}

\title{From Traces to Work Representations: Supporting Sensemaking of Long-Horizon AI Agent Work}

\input{Meta/authors}

\renewcommand{\shortauthors}{Zheng et al.}

\input{Sections/abstract}
\input{Meta/ccsxml}

\begin{teaserfigure}
 \includegraphics[width=\textwidth]{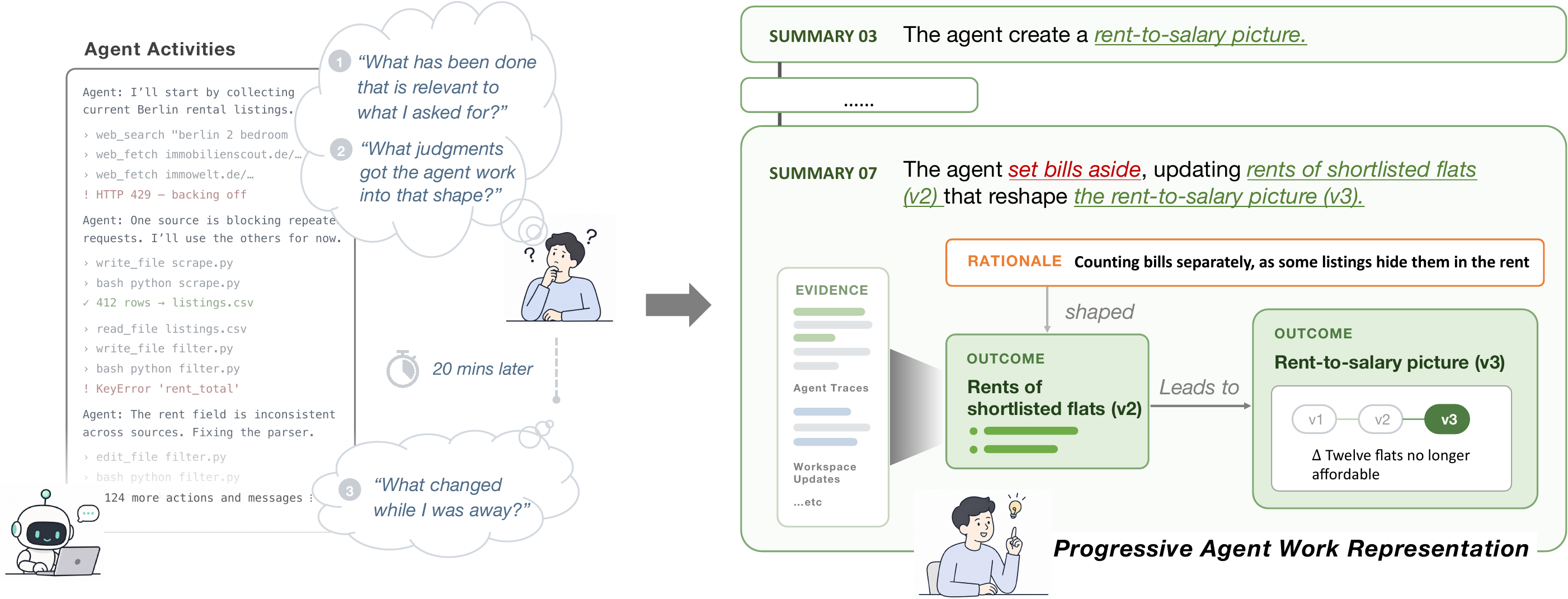}
  \caption{\tool transforms heterogeneous agent traces and workspace changes into a progressive representation of versioned Outcomes and Rationales, helping users understand what has been accomplished, why the work took its current form, and what changed while they were away.}
  \Description{Two-part illustration. On the left, a long log of agent activities (messages, web searches, file writes, errors) faces a confused user who asks: what has been done that is relevant to what I asked for, what judgments got the work into that shape, and, after 20 minutes away, what changed while I was away. An arrow points to the right, where PARSE shows a sequence of time-window summaries. The latest summary states that the agent set bills aside and updated the rents of shortlisted flats (version 2), which reshaped the rent-to-salary picture (version 3). Below it, a Rationale card (counting bills separately) shaped an Outcome card (rents of shortlisted flats), which leads to another Outcome card (rent-to-salary picture) with a version history from v1 to v3 noting that twelve flats are no longer affordable. An evidence panel links the cards to agent traces and workspace updates.}
  \label{fig:teaser}
\end{teaserfigure}

\maketitle

\input{Sections/01-introduction}

\input{Sections/02-related-work}

\input{Sections/03-method}

\input{Sections/04-experiment}

\input{Sections/06-discussion}

\section{Conclusion}

Long-horizon AI agents create a sensemaking problem for returning users: execution may be observable, yet the evolving state of the delegated work still has to be reconstructed. We introduced PARSE, which progressively represents agent work through versioned Outcomes and Rationales, their relationships, and inspectable evidence. In our study, PARSE improved task-relevant understanding while reducing sensemaking time compared with periodic activity summaries. These findings suggest that supporting oversight requires not only summarizing what agents do, but also externalizing what their work has become.

\input{Sections/ack}

\bibliographystyle{ACM-Reference-Format}
\bibliography{sample-base}

\input{Sections/appendix}

\end{document}

%% file: Meta/commands.tex
\usepackage{xspace}
\usepackage{pifont}
\usepackage{tabularx} %
\usepackage{threeparttable,enumitem,array}

\renewcommand{\arraystretch}{1.15}

\usepackage{tikz}
\usepackage{xcolor}

\definecolor{uicpurple}{HTML}{5B2387}

\newcommand{\uic}[1]{%
  \tikz[baseline=(char.base)]{
    \node[
      circle,
      fill=uicpurple,
      text=white,
      inner sep=1pt,
      minimum size=1.1em,
      font=\sffamily\bfseries\scriptsize
    ] (char) {#1};
  }%
}

\newcommand{\tool}{PARSE\xspace}

\usepackage{multirow}

\newcommand{\cut}[1]{\textcolor{red}{}}

\newif\ifshowrevisions
\showrevisionsfalse   %
\definecolor{rvcolor}{HTML}{0057D9}
\ifshowrevisions
  \newcommand{\rv}[1]{\textcolor{rvcolor}{#1}}
\else
  \newcommand{\rv}[1]{#1}
\fi

\AtBeginDocument{

}

%% file: Meta/authors.tex
\author{Chengbo Zheng}
\orcid{0000-0003-0226-9399}
\affiliation{%
  \institution{The University of Queensland}
  \city{Brisbane}
  \country{Australia}}
\email{chbozheng@gmail.com}

\author{Yujie Zheng}
\orcid{0000-0002-2350-5656}
\affiliation{%
  \institution{Tongji University}
  \city{Shanghai}
  \country{China}}
\email{yujiezheng727@outlook.com}

\author{Shuai Ma}
\orcid{0000-0002-7658-292X}
\correspondingauthor
\affiliation{%
  \institution{Institute of Software, Chinese Academy of Sciences}
  \city{Beijing}
  \country{China}}
\email{mashuai@iscas.ac.cn}

%% file: Sections/abstract.tex
\begin{abstract}
AI agents increasingly perform long-horizon work through extended sequences of tool calls, file edits, and decisions. Because users may return only intermittently, they must understand an evolving body of work they did not directly perform or continuously observe. Existing agent interfaces represent execution mainly through traces or activity summaries, leaving users to reconstruct the task-semantic state of the delegated work to the agent. We characterize this as a representation gap in long-horizon agent oversight. Drawing on sensemaking theory, we introduce Progressive Agent-work Representation for Sensemaking (PARSE), which represents execution as an evolving structure of versioned Outcomes and Rationales, their consequential relationships, and inspectable evidence. This progressive representation allows returning users to start an externalized understanding of the work rather than fully construct it from execution records. In a controlled within-subject study (N=34), PARSE improved task-relevant understanding and reduced the time required to reach it compared with periodic activity summaries, without significant differences in perceived workload or subjective experience. Our findings show that externalizing the task-semantic structure of agent work can reduce sensemaking costs during intermittent oversight.

\end{abstract}

%% file: Meta/ccsxml.tex
\ccsdesc[500]{Human-centered computing~Interactive systems and tools}
\ccsdesc[300]{Human-centered computing~Empirical studies in HCI}
\ccsdesc[100]{Computing methodologies~Artificial intelligence}

\keywords{AI agents, long-horizon tasks, sensemaking, agent oversight, work representation, human--AI interaction}

%% file: Sections/01-introduction.tex
\section{Introduction}

LLM agents increasingly work autonomously for extended periods.
Given a single instruction, contemporary agents may work for tens of minutes or hours, accumulating extensive tool use, intermediate results, and revisions across tasks such as software engineering, data analysis, and literature synthesis~\cite{johnston2026shift}.
Recent work characterizes this
as a shift from turn-by-turn assistance toward delegated agentic work~\cite{feng2025levels,johnston2026shift}: the user can state a goal and let the agent work toward it with little moment-to-moment involvement.

Delegating long-horizon tasks to LLM agents changes how a person makes sense of the agent's work.
It is unrealistic to expect someone to watch an hour of execution, and the point of delegating was to spend that hour elsewhere.
What users do instead is look in from time to time~\cite{grunde2026overseeing}.
Consider a user who intermittently returns to an agent working out rental strategies for a given salary. 
At each return, they face not a single response but an unfinished body of interdependent results, assumptions, and revisions accumulated in their absence.
The user must reconstruct work they did not perform or continuously observe~\cite{subramonyam2024bridging,tankelevitch2024metacognitive,iqbal2007disruption}, even though effective oversight depends on understanding what the agent has done~\cite{sterz2024oversight}.
As more work accumulates between check-ins, this reconstruction becomes increasingly costly and may reduce the thoroughness of evaluation~\cite{ackerman2014diminishing}.

Agent work is rarely hidden.
AI agent applications such as OpenAI Codex and Claude Code expose execution as it happens, including the commands run, the files changed, the tools invoked, and the agent's narration of what it is doing.
Recent research has also explored abstracting such traces into higher-level actions or activities~\cite{sheng2026dills, desmond2025agent,gao2026graph}.
These traces provide valuable provenance and debugging information for AI agent developers~\cite{sheng2026dills}.
We argue, however, that they remain a less helpful representation when general users need to oversee the work.
Traces and their summaries describe agent work in an action space.
\textbf{A person overseeing the agent instead needs to understand the delegated work in a task-semantic space, that is, which task outcomes have been produced or updated and why.}
An activity summary may report that the agent wrote and ran an analysis script.
However, a general user may instead need to know what the analysis produced (\autoref{fig:teaser}) --- for example, which listings remained and what the resulting rent distribution implies.
Such task-relevant outcomes may be inferred from agent activities, but the inference is left to the user.

\textbf{In this paper, we ask what representation of an in-progress agent run allows a user to understand the state of the delegated work more efficiently.}
We draw insights from \textit{sensemaking theories}.
Sensemaking is the construction of a representation that makes the task's questions easier to answer, and its cost lies not in reading the data but in finding and instantiating such a representation~\cite{russell1993cost,pirolli2005sensemaking}.
Three parts of that cost matter for understanding agent work.
One is \textit{encoding}, where scattered execution has to be turned into units that carry task meaning.
Another is \textit{structuring}, where those units have to be related so that the resulting representation can answer the user's questions.
A third cost arises specifically from long-horizon work: the agent's work continues to grow between user visits, while the execution trace does not preserve the sensemaking the user has already done.
A returning user therefore cannot simply resume the representation they built earlier, but must recover it from memory and update it against an increasingly long trace.
We argue that an effective representation for sensemaking of agent work should therefore externalize the encoding and structuring for the user, while preserving the resulting structure across visits so that each return extends previous understanding rather than restarting it.

Based on this perspective, we introduce \textbf{Progressive Agent-work Representation for Sensemaking (PARSE)}, a framework for supporting oversight of long-horizon agent work.
\tool organizes agent execution around versioned \textit{Outcomes} --- the task-relevant results being produced --- and \textit{Rationales} --- the consequential judgments that shape them --- together with their \textit{relationships} and \textit{revisions}.
\tool also describes the dependencies among these objects and maintains them as they are revised.
The representation is progressive in the sense that it is maintained and revised alongside execution rather than compiled at the end.

We evaluated \tool in a controlled within-subject study (N=34) in which participants followed long-running agent tasks at multiple checkpoints during execution.
At each checkpoint, participants returned to an agent already in progress, inspected the work accumulated so far, and answered questions testing their task-relevant understanding of that work.
We compared \tool against a baseline that provided summaries of agent activities over fixed periods.
We examined participants' objective understanding of the agent's work, the time required to make sense of it, perceived workload, and subjective experience.
Our results show that \tool helped participants understand long-horizon agent work more accurately and in less time, without a significant difference in perceived workload or subjective experience.
Qualitative feedback further suggests that \tool reduced the need to reconstruct task meaning from activity-level records by externalizing the task-semantic structure of the evolving work.

This work makes three contributions:
\begin{itemize}
    \item We characterize a representation gap in long-horizon agent oversight: returning users must reconstruct the task-semantic state of delegated work from execution-oriented traces and summaries.
    \item We introduce \tool, a sensemaking-derived framework that represents evolving agent work through versioned Outcomes and Rationales, their consequential relationships, and inspectable evidence.
    \item Through a controlled study, we provide empirical evidence that \tool improves users' understanding of delegated agent work while reducing the time required to make sense of it.
\end{itemize}

%% file: Sections/02-related-work.tex
\section{Related Work}

\subsection{Human--Agent Collaboration}

LLM agents are shifting human--AI collaboration from turn-by-turn
assistance toward delegation of temporally extended work.
\citet{feng2025levels}'s levels-of-autonomy framework characterizes this shift through changing user roles, from operator and collaborator to consultant, approver, and observer.
Empirical studies of coding agents similarly show that greater automation changes when people author, inspect, and integrate work.
\citet{chen2026codewithme} found that AI agents can write files and execute code with less moment-to-moment effort from developers, but make understanding agent behavior increasingly important. 
Delegation is therefore not only a change in interface style but a change of how initiative and responsibility are distributed over the duration of a task.

Prior systems have explored different allocations of initiative across planning and execution. 
Plan-Then-Execute exposes a stepwise plan and execution process so that users can remain involved at both stages \cite{he2025planthenexecute}. 
In data analysis, WaitGPT visualizes generated code as it unfolds to support monitoring and steering during execution \cite{xie2024waitgpt}, while interactive task decomposition makes assumptions, plans, and generated code editable to improve
steering and verification \cite{kazemitabaar2024steering}. 
Cocoa goes further by using interactive plans as a shared representation through which a person and agent can interleave co-planning with co-execution \cite{feng2026cocoa}.

These systems make intervention possible at planning or execution moments. 
Yet delegation also means that users may not be present at those moments.
After an absence, they must first recover an understanding of what the agent has done and how the work has changed. 
Sidekick explicitly addresses this temporal pattern by providing ambient progress cues while a computer-use agent runs in the background, and multimodal action summaries and replay when users resume interaction \cite{chang2026sidekick}. 
Our work focuses on this returning-user setting while for long-horizon LLM agents working on less visible tasks, and study how users efficiently understand what accumulated and changed while they were absent.

\subsection{Oversight of LLM Agents}

Effective oversight requires more than the technical ability to pause or redirect a system. 
\citet{sterz2024oversight} argue that an overseer needs both
causal power over the system and epistemic access to the information required to exercise that power, together with the capacity and intention to act.
Recent research found that, in practice, developers using software agents perform several forms of oversight, including a priori control, co-planning, real-time monitoring, and post hoc review \cite{dhanorkar2026oversight}. 
As agents undertake longer tasks, epistemic access becomes difficult because relevant information is distributed across plans, messages, tool calls, artifacts, and revisions.

A growing set of tools improves this access by exposing or abstracting the agent process. 
AGDebugger helps developers navigate long multi-agent conversations and edit or reset earlier messages
\cite{epperson2025interactive}. 
\citet{gao2026interpret} propose a hierarchical taxonomy for interpreting runtime agent behavior, while \citet{sheng2026dills} propose DiLLS, which organizes multi-agent behavior into layered summaries of activities, actions, and operations to support failure diagnosis.
These systems substantially improve trace navigation and diagnosis, but many are explicitly oriented toward researchers or developers debugging agent behavior, and their primary representational units remain messages, actions, behavioral
categories, or workflow steps.

Empirical work also cautions that better process exposure does not automatically produce better oversight. 
\citet{grunde2026overseeing} found that structuring review around task requirements and agent assumptions sped up error finding, but did not meaningfully improve accuracy and could increase false confidence.
A comparison of four computer-use-agent oversight strategies likewise found that the structure of oversight affected whether users encountered problematic actions more reliably than whether they corrected those actions once visible \cite{chen2026comparing}. 
These results suggest that the key problem is not simply to compress a trajectory, but to make decision-relevant aspects of the work legible in a form that supports judgment.

Very recent work has begun to explore task-oriented structured oversight of long-running agent workflows. 
AdaLens organizes plans, findings, and data elements into a storyline for monitoring and steering long-running agentic data analysis \cite{liu2026adalens}. 
MUSE restructures data-science-agent traces into multiple levels of workflow semantics and supports in-context verification and repair \cite{chen2026muse}. 
Both are designed around in-situ inspection and steering of an ongoing data analytical workflow. 
Our study instead considers \textit{returning users} in \textit{broader long-horizon tasks}, including everyday decision-oriented tasks that may combine information gathering, data analysis, comparison, and synthesis. We focus on helping users understand what delegated agent work has become after progressing in their absence.

\subsection{Sensemaking of Delegated Agent Work}

Sensemaking provides a theoretical account of why reviewing agent traces is difficult even when the underlying information is available. 
Russell et al. define sensemaking as searching for a representation and encoding data in that representation to answer task-specific questions \cite{russell1993cost}. 
Their learning-loop complex distinguishes finding a useful representation, instantiating it with information, and revising it when newly encountered ``residue'' does not fit. 
The cost of sensemaking therefore depends not only on accessing information, but also on how it is represented for subsequent reasoning.
Pirolli and Card differentiate \textit{foraging}, i.e., finding and extracting information, from \textit{sensemaking}, where information is organized into schemas and insights \cite{pirolli2005sensemaking}. 
Klein et al. similarly describe sensemaking as iteratively fitting evidence to an explanatory frame \cite{phillips2007data}.
\rv{
More broadely, sensemaking is also framed as the ongoing, retrospective construction of plausible explanations~\cite{weick1995sensemaking}.
\citet{dervin1998sense} describes sensemaking as bridging the gaps that arise as a person's situation changes.
This maps to our target scenario, where a user \textit{returns} to an agent that kept working.
}

\rv{
Our work builds mainly on theories that frame sensemaking as searching for suitable representations~\cite{russell1993cost, pirolli2005sensemaking}, which most directly address how information is organized for reasoning.
}
Applied to agent work, traces and files offer information, but leave users to construct the task-semantic structure of what the work has become.
HCI systems have reduced sensemaking costs by integrating information gathering with external organization and by supporting multiple levels of abstraction, comparison, and revisitation~\cite{rachatasumrit2021forsense,kuznetsov2022fuse, suh2023sensecape, gero2024supporting}. 
In these systems, however, the user generally remains the active sensemaker who constructs or edits the representation.

Delegated agent work may change this arrangement. 
Generative AI already places substantial metacognitive demands on users to evaluate outputs, decide whether to rely on them, and regulate how much effort to invest \cite{tankelevitch2024metacognitive}.
Evaluating whether an output satisfies the intended goal is itself a distinct ``gulf of envisioning'' \cite{subramonyam2024bridging}. 
With a long-running agent, users must evaluate work they did not perform or continuously observe. 
On returning, they must reconstruct task-relevant units, their relationships, and revisions from a growing heterogeneous record before evaluating the current state against their goal. 
We therefore frame intermittent oversight as progressive sensemaking and argue for representations that evolve with the agent's work while preserving what has already been encoded and structured.

%% file: Sections/03-method.tex
\input{Sections/03-1-design-requirements}

\input{Sections/03-3-system}

%% file: Sections/03-1-design-requirements.tex
\section{Design Requirements for Sensemaking of Long-Horizon Agent Work}
\label{sec:design-requirements}

We derive five design requirements for supporting oversight of long-running agent work. 
The five requirements combine three operations derived from sensemaking theory with two constraints introduced by intermittent oversight. 
DR1–DR3 externalize the encoding, structuring, and updating of a representation. 
DR4 preserves continuity across return visits, while DR5 preserves epistemic access to the underlying execution.
We further refined how these requirements were instantiated through a formative pilot with 11 participants (Appendix~\ref{app:pilot}), which motivated the final chronological scaffold, narrative entry point, and explicit presentation of revisions.

\textbf{DR1: Encode execution into task-semantic work objects.}
Sensemaking begins by selecting information from a larger stream and encoding it into a representation that serves the questions at hand \cite{russell1993cost,pirolli2005sensemaking}.
Agent traces instead expose searches, tool calls, and short messages.
They provide provenance but leave users to judge which combinations of actions amount to anything consequential.
Prior work likewise finds action-level review costly, with users wanting representations oriented toward the task outcome \cite{grunde2026overseeing}.
The representation should therefore encode execution into task-semantic work objects, recognizable units for evaluating the evolving work rather than recounting how the agent operated.

\textbf{DR2: Externalize how work objects fit together.}
Extracted pieces must be organized into schemas that support reasoning over larger structures and relating evidence to hypotheses \cite{pirolli2005sensemaking,russell1993cost}.
Individual results are likewise insufficient when their significance is relational.
For example, the agent's judgment can shape follow-up analysis; one result enables another; several jointly produce a deliverable.
Left implicit, these relations must be reconstructed from temporal proximity or scattered descriptions, which is costly once evidence and relations exceed working memory \cite{pirolli2005sensemaking}.
The representation should therefore make this structure explicit, showing how objects contribute to the delegated goal and how one shapes, supports, enables, or qualifies another.

\textbf{DR3: Maintain object identity and expose consequential revisions.}
Sensemaking is iterative: representations are revised as new information arrives or prior interpretations fail to fit \cite{russell1993cost}, and long-running agent work behaves the same way, refining results and reconsidering judgments~\cite{wang2026long}.
Showing only the latest state hides these changes; replaying every intervening action makes users reconstruct them effortfully.
The representation should therefore give each work object a stable identity across revisions and surface consequential deltas, including what changed and what prompted it, so a returning user updates an understanding rather than rebuilding one.

\textbf{DR4: Preserve temporal continuity across intermittent oversight.}
Semantic abstraction should not erase the temporal context in which work unfolded.
Users leave and return after substantial execution has occurred, and struggle to reconstruct context after such absences without structured accounts of what was completed in the interim \cite{chang2026sidekick}.
Time is also a useful schema in its own right.
Pirolli and Card treat timelines as one way to coordinate many events during schematization \cite{pirolli2005sensemaking}.
Chronology should nonetheless not be the sole organization: users should also be able to reorganize the same objects around task structure.

\textbf{DR5: Keep abstractions grounded in inspectable evidence.}
Abstraction creates a tension: long traces are hard to inspect, but summarizing too aggressively removes the details needed to detect an error, and oversight depends on epistemic access to sufficient information \cite{sterz2024oversight}.
The representation should reduce how much evidence users must process without asking them to accept its abstractions on faith.
To this end, every work object and relation should retain a path back to the execution records, workspace changes, or artifacts it was derived from.

%% file: Sections/03-3-system.tex
\section{Progressive Agent Work Representation for Sensemaking (PARSE)}
\label{sec:pwr}

PARSE is a representation framework instantiated as a plugin and web interface for LLM agents. 
While the underlying agent performs the delegated task, PARSE observes its execution and workspace changes, progressively extracts work objects and their revisions and relationships, and renders the resulting history for returning users. 
This section first defines the representation, then presents the interface and computational pipeline that maintain it during execution.

\input{Sections/03-2-framework}

\subsection{Interface Design}
\label{sec:interface}

\begin{figure*}[t]
    \centering
    \includegraphics[width=\textwidth]{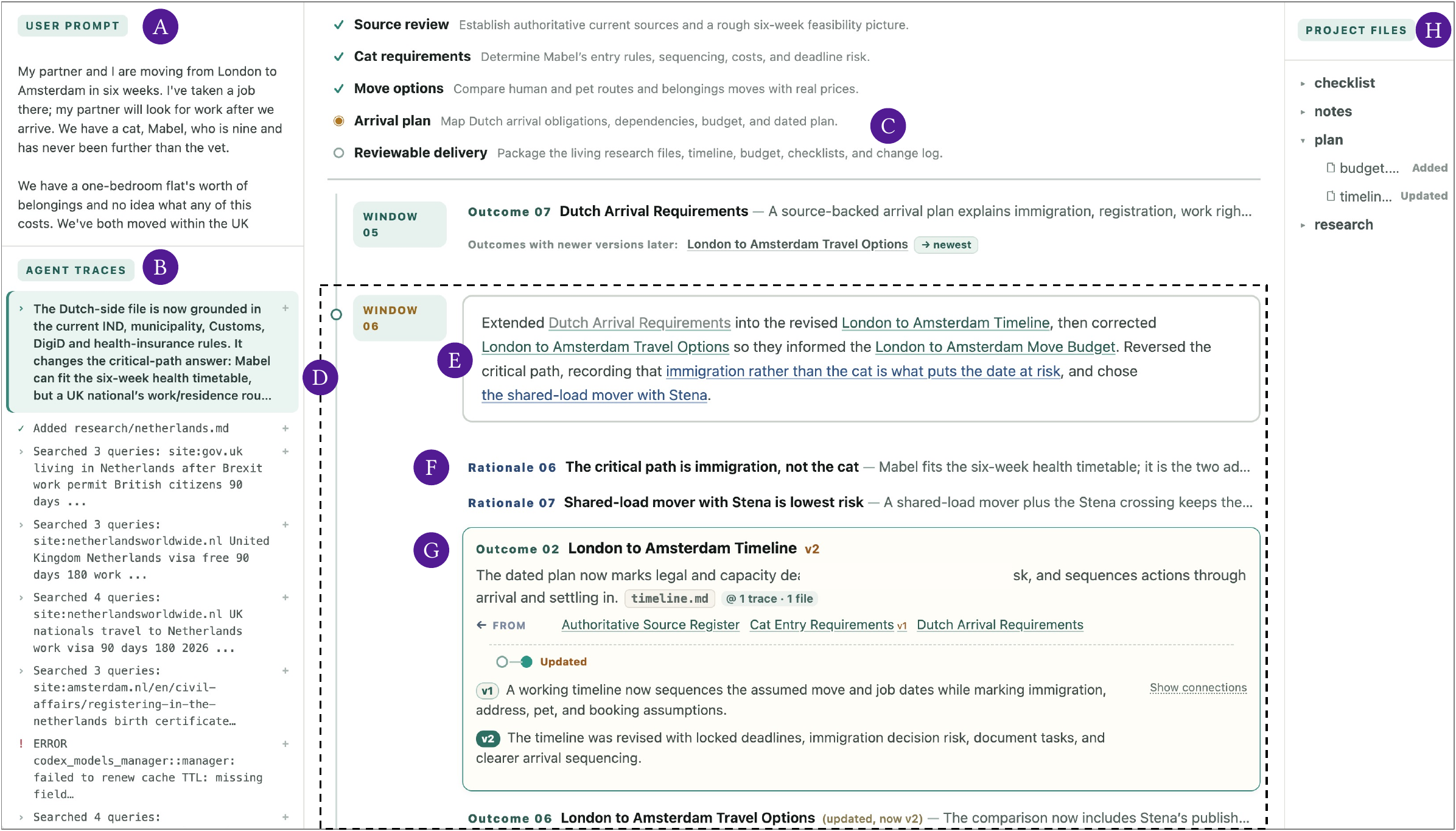}
    \caption{The PARSE interface: the user request (A), agent execution trace (B), sub-task outline (C), chronological time windows (D), window narratives (E), Rationales (F), Outcomes (G), and the agent workspace (H).}
    \Description{Screenshot of the three-panel PARSE interface for a relocation task. The left panel shows the user's prompt (A) and a scrolling list of agent trace entries such as web searches and errors (B). The right panel shows the project file tree with added and updated files (H). The central panel starts with a sub-task outline with completion status (C), followed by chronological time windows along a vertical line (D). Each window opens with a short narrative whose underlined object names link to cards below (E), followed by collapsed Rationale rows (F) and an expanded Outcome card showing its current version, links to the objects it draws from, and a two-entry version history (G).}
    \label{fig:interface}
\end{figure*}

\tool presents the evolving agent work through a three-panel interface (\autoref{fig:interface}).
The left panel includes the execution context commonly exposed by agent applications: the user's request \uic{A} and the agent trace \uic{B}, including messages, tool calls, errors, and so on.
The right panel shows the agent's workspace as a file tree \uic{H}.
Between them, the central panel renders a progressively maintained representation of the agent work.
Rather than replacing traces and files, this representation provides a task-semantic layer over them.
For example, after returning to an ongoing relocation task, a user can first see from the latest window that new immigration requirements changed the travel plan (\autoref{fig:interface} \uic{F}), then inspect the revised timeline \uic{G} and the rationale behind the change without replaying the agent's searches and tool calls.

\subsubsection{Following Work Progress both over Time and by Task}
To preserve the temporal continuity of a long-running task (DR4), \tool organizes the central view by consecutive \emph{time windows} \uic{D}. 
Windows appear from oldest to newest along the run's timeline, so a returning user can locate newly accumulated work relative to what they may have seen previously.
Each window begins with a short \emph{narrative} \uic{E} describing how the agent work changed during that period, centering around extracted work objects.

The narrative is not an activity summary: the narrative names the Outcomes and Rationales created or revised in the window and describes how they fit together.
For example, the narrative of \autoref{fig:interface} \uic{E} does not report that the agent searched immigration websites or edited files; instead, it explains that \emph{Dutch Arrival Requirements} changed the \emph{London to Amsterdam Travel Options}, which then informed the \emph{Move Budget}.
Mentions of work objects in the narrative are visually distinguished and act as links to the corresponding objects below.
The narrative therefore provides an overview from which users can move to the underlying structured representation when detailed work requires closer inspection.

\begin{figure*}[t]
    \centering
    \includegraphics[width=\textwidth]{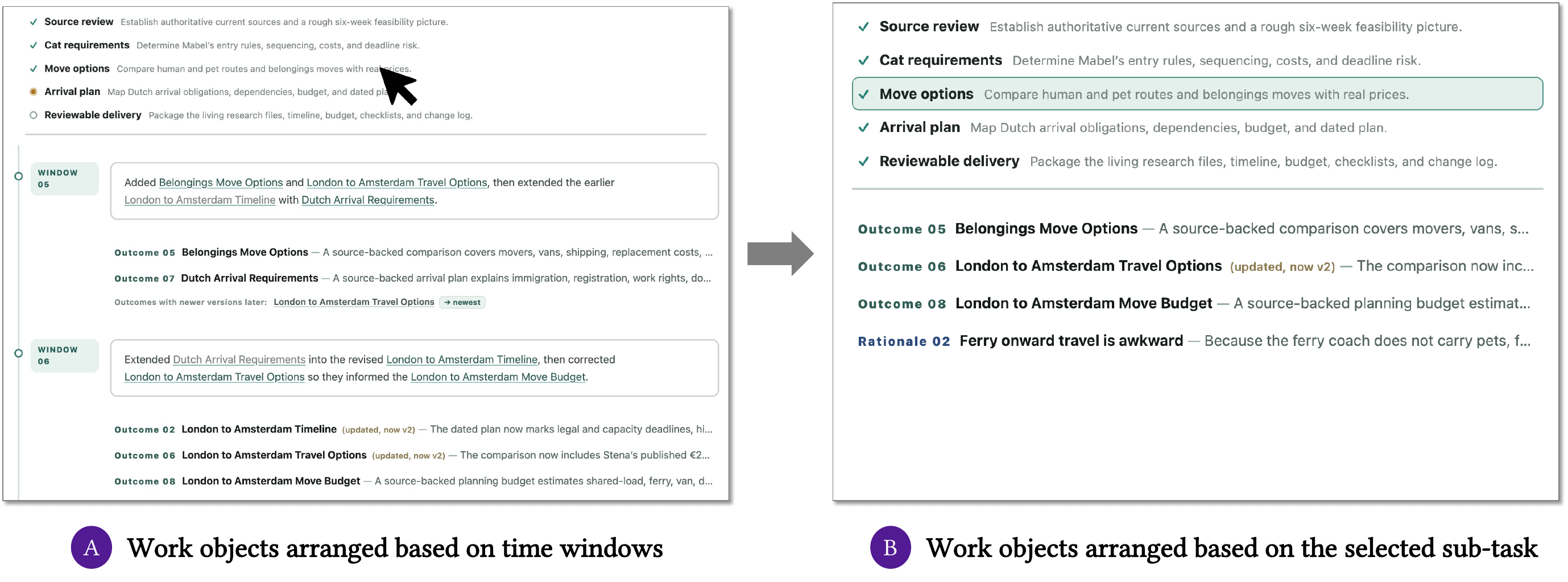}
    \caption{PARSE supports complementary temporal and task-oriented views of agent work. Work objects are organized chronologically by time windows by default (A) and can be reorganized around a selected sub-task (B).}
    \Description{Two screenshots connected by an arrow. On the left (A), the central panel lists work objects grouped by consecutive time windows, each window beginning with a narrative, while the cursor selects the Move options sub-task in the outline above. On the right (B), after selection, the outline highlights Move options and the panel lists only the Outcomes and Rationale associated with that sub-task, regardless of the window in which they appeared.}
    \label{fig:filter}
\end{figure*}

Chronology is the default organizing scaffold, but not the only one.
A pinned \emph{sub-tasks outline} \uic{C} shows the parts of the task that the working agent has declared, together with their current status.
Selecting a sub-task reorganizes the central view around it, showing only the Outcomes and Rationales associated with it (\autoref{fig:filter}).
For example, selecting ``\textit{Arrival plan}'' filters out unrelated work objects (~\autoref{fig:filter}).
Users can therefore move between two complementary structures of the same work: 1) \textit{a temporal view} for reconstructing what accumulated and changed during the run, and 2) \textit{a task-oriented view} for inspecting the current state of one part of the agent work.

\subsubsection{Inspecting Work Objects.}

\begin{figure}
    \centering
    \includegraphics[width=\linewidth]{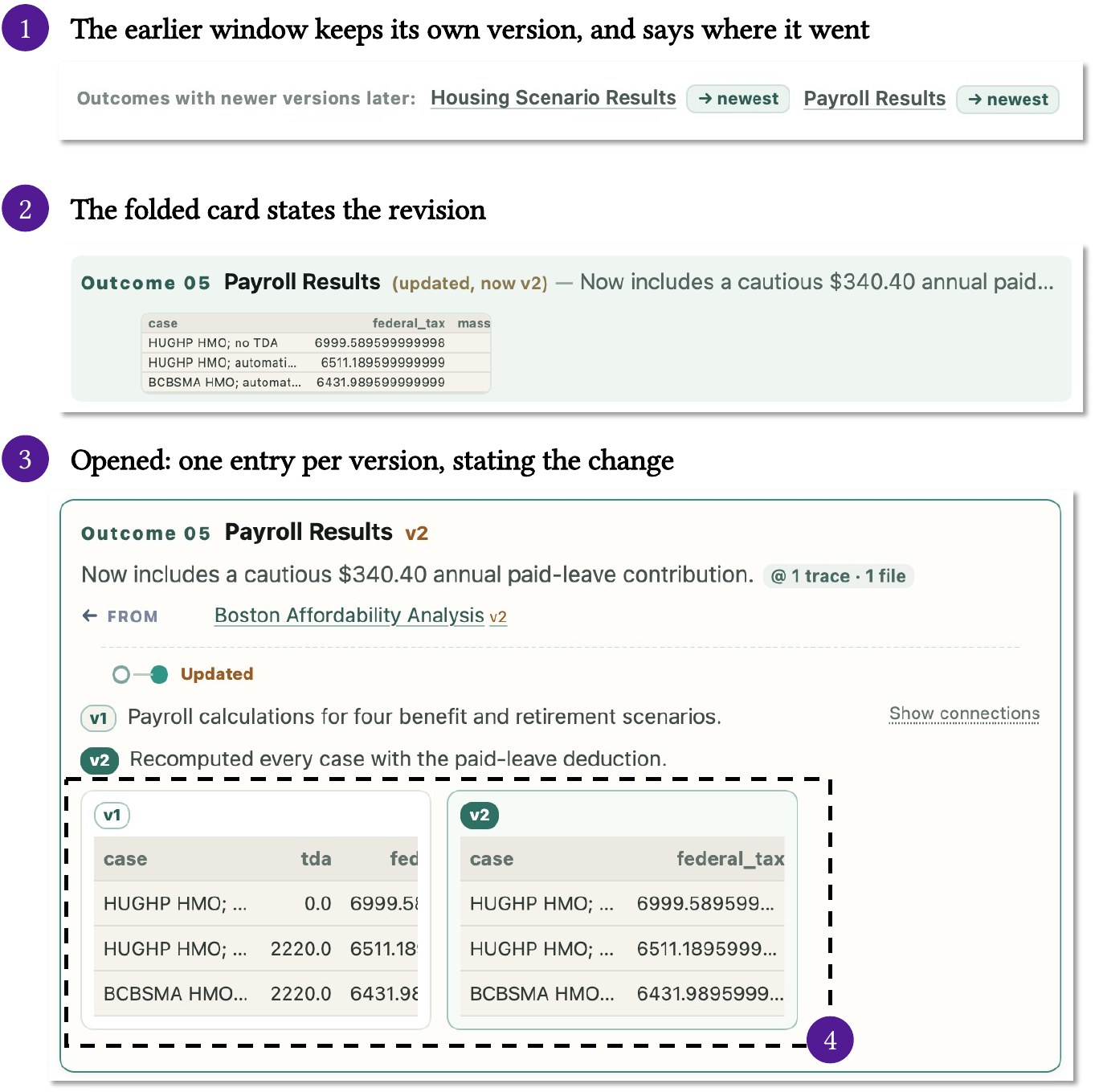}
    \caption{PARSE preserves work-object identity across revisions.}
    \Description{Three numbered interface excerpts. (1) An earlier time window keeps a line listing Outcomes with newer versions later, each with a link to the newest version. (2) A collapsed Outcome card titled Payroll Results is marked as updated to version 2 and states the change, with a small preview table. (3) The expanded card shows version 2 with a link to the object it draws from and a version history: v1 computed payroll for four scenarios, and v2 recomputed every case with a paid-leave deduction. (4) Below, the v1 and v2 tables are shown side by side for comparison.}
    \label{fig:versions}
\end{figure}

Within each window, \tool presents the parts of agent work that matters to the delegated task as Outcomes and Rationales (DR1).
Rationales \uic{F} surface consequential judgments while Outcomes \uic{G} expose inspectable components of the work being produced.
The two work objects are collapsed by default into compact rows containing their type, title, and current result, allowing users to scan a long run without opening every object.
An object that has changed since its earlier appearance additionally signals that it has been updated and identifies its current version.
The Outcomes card further exposes the work itself in a form appropriate to the artifact rather than only describing it in prose.
\tool currently renders datasets as bounded tables, charts and images as their captured visual form, webpages in a sandboxed frame, code changes through the files they affect, and pipelines as ordered stages.
This allows users to inspect the work product itself rather than infer it from the agent's description. 
For example, a user wants to see how the agent estimates the payroll can have the table produced by the agent ready (\autoref{fig:versions} \uic{2}).

Selecting an object expands it in place to show greater details (e.g., \uic{G} in \autoref{fig:interface}), including its connections with other objects, grounded evidence of the object, and its version history.
In this way, \tool supports an overview-first, detail-on-demand interaction pattern~\cite{shneiderman2003eyes}.

\subsubsection{Following How the Work Fits Together}
To externalize structure that users would otherwise have to reconstruct across separate results and judgments (DR2), PARSE establishes directional relationships between work objects.
Such relationships are first manifested in the top narrative of the time window.
To preserve relational context as users inspect an individual work object, the expanded card distinguishes the earlier objects it draws \emph{from} from and the objects it \emph{leads to}, naming each connected object directly.
In ~\autoref{fig:interface}, the narrative states that revised travel options informed the move budget, while opening the Outcome card reveals the specific object-level connection and allows the user to trace where the revision originated.
Selecting a connected object navigates to and opens that object, allowing users to follow the relationship chain.

We expose these relationships locally rather than rendering the full work history as a node-link graph. 
As a long-running task accumulates objects and connections, a global graph can become visually dense. 
Local \textit{From}/\textit{Leads to} links instead expose the dependencies immediately relevant to the object being inspected, while the window narrative provides a broader account of how multiple objects fit together.

\subsubsection{Reviewing What Changed}
\tool maintains the identity of a work object when the agent revises it, rather than presenting each revision as unrelated new work (DR3).
Revisions do not rewrite the history of earlier windows.
When a work object receives a newer version, its earlier appearance remains in the original window but is collapsed into a compact reference that points to the latest version (Fig.~\ref{fig:versions} \uic{1}).
The latest card displays its version number, and expanding it reveals a version history in which each entry states the consequential change introduced by that revision \uic{2} \uic{3}.
For example, in Fig.~\ref{fig:versions}, a user who previously saw the payroll result does not encounter a new unrelated Outcome after revision. Instead, the same Outcome now exposes that v2 was introduced because paid-leave deductions were added, with both versions available for comparison.
For inspectable artifacts, users can further open the corresponding versions themselves, enabling direct comparison of, for example, two versions of a table or graphical result \uic{4}.

\subsubsection{Grounding the Representation in Execution Evidence.}

Every abstraction in the central panel remains connected to the records from which \tool derived it (DR5).
Work objects expose the trace events and workspace files that support them.
Following these evidence links filters or navigates the trace panel \uic{B} and identifies the corresponding files in the workspace \uic{H}.
Users can therefore begin with the compact task-semantic representation and descend to commands, agent messages, tool results, or files when they need to verify how a result was obtained.
The surrounding trace and workspace panels consequently serve as inspectable provenance for \tool rather than as competing representations that users must reconstruct on their own.

\subsection{Computational Pipeline to Derive the Representation}
\label{sec:derivation}

\begin{figure*}[t]
    \centering
    \includegraphics[width=\textwidth]{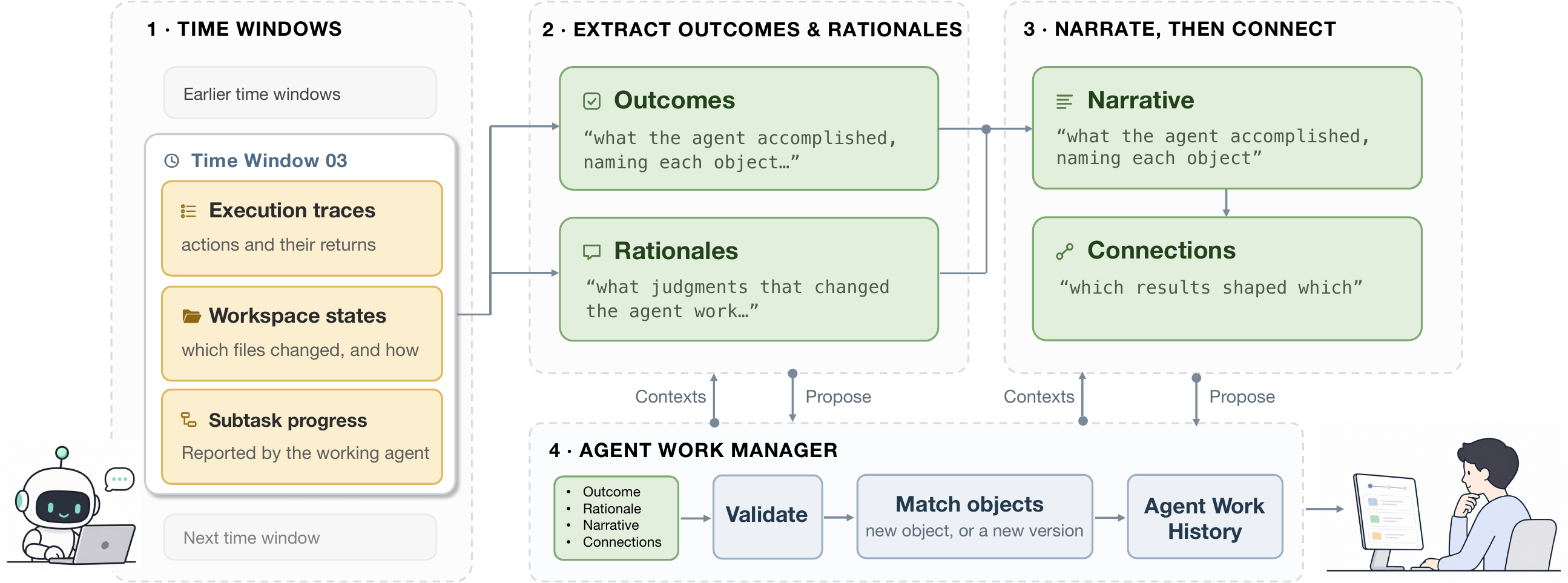}
    \caption{\tool's computational pipeline.}
    \Description{Pipeline diagram in four stages. Stage 1, time windows: each window collects execution traces, workspace states, and sub-task progress reported by the working agent. Stage 2: two parallel LLM calls extract Outcomes and Rationales from the window. Stage 3: a further call writes the window narrative and then proposes connections between objects. Stage 4, the Agent Work Manager, receives the proposed Outcomes, Rationales, narrative, and connections, validates them, matches each object as new or as a new version of an existing object, and commits it to the Agent Work History, which also provides context back to stages 2 and 3 and is rendered to the user.}
    \label{fig:architecture}
\end{figure*}

\tool is driven through the pipeline shown in \autoref{fig:architecture}
LLM calls propose the semantic content of the representation, while a central \emph{Agent Work Manager} validates these proposals and maintains the persistent identities, revisions, relationships, and evidence of work objects.
The resulting history is progressively rendered by the interface described in ~\autoref{sec:interface}.

\subsubsection{Capturing Work into Time Windows.}

\tool observes three complementary streams during execution:
\begin{itemize}
    \item \emph{Execution traces} capture the agent's actions and their returns. They provide the record of how the agent worked.
    
    \item \emph{Workspace states} capture changes to the agent's current workspace. They record which files were modified and how they differ from previous states, providing evidence for inspecting produced Outcomes.
    
    \item \emph{Agent semantic signals} capture the task structure declared by the working agent through a lightweight skill. The agent can updates its sub-tasks progress with brief reasons. These signals support the subtask list in the interface, but do not directly author the work objects, narratives, or relationships shown to users.
\end{itemize}

\tool groups these observations into consecutive \emph{time windows}.
The same windows are used for semantic processing and chronological presentation, allowing each interface window to correspond to a specific interval of accumulated agent work.
All observations retain their provenance, allowing later abstractions to remain linked to the trace events and workspace changes that support them.

\subsubsection{Extracting Outcomes and Rationales}

When a time window closes, \tool uses two parallel LLM calls to identify the task-semantic work that emerged during that interval.
One proposes \emph{Outcomes}---the inspectable products or results that the agent created or changed---while the other proposes \emph{Rationales}---the consequential judgments that shaped the work.
Routine execution that does not contribute meaningful task-semantic content need not become a work object.
\rv{Specifically, an Outcome must be 1) relevant to the user's request, 2) inspectable or usable by the user, and 3) supported by the agent's execution records. 
A Rationale is considered consequential when it is a choice, constraint, or uncertainty that changes the agent's subsequent steps.
}

The extractors receive the current subtask outline and the existing Agent Work History as context.
This allows a newly observed result to be associated with the relevant subtask and, importantly, to be proposed as a revision of an existing object rather than automatically treated as a new object.
The proposed objects and their supporting evidence are then passed to the Agent Work Manager before becoming part of the representation.
As execution continues, PARSE repeatedly closes the current window, derives and commits its task-semantic representation, and then begins the next window, so the Agent Work History grows progressively alongside the agent's work.

\paragraph{Reconstructing work independently from the working agent.}
PARSE intentionally derives its task-semantic representation through separate LLM calls over the recorded execution and workspace evidence, rather than asking the working agent to directly self-report the Outcomes and Rationales it believes it produced.
This separation does not guarantee that the resulting representation is perfectly faithful: the external model may still omit, merge, or misinterpret aspects of the underlying work.
Its purpose is instead to decouple representation from the working agent's own account and to reconstruct the work from observable records that remain available for inspection.
Accordingly, PARSE treats the generated work objects as abstractions over evidence rather than as authoritative descriptions of the run; each object retains links to the execution or workspace evidence from which it was derived (DR5).

\subsubsection{Narrating the Window and Building Relationships}
Once the window's work objects have been established, a third LLM call connects them and earlier objects.
The LLM is instructed to first write the window's \emph{narrative}, describing the work accomplished or changed during the interval while referring to each new Outcome and Rationale, and any previous objects the new ones build on.

\tool then proposes relationships among the work objects, such as a Rationale shaping an Outcome or one Outcome contributing to another.
By putting Narration generation before building relationships: \tool only exposes a relationship when both of its endpoints have been surfaced in the narrative, keeping the relationship structure reachable from the user's primary entry point.
Validated relationships become the \emph{From} and \emph{Leads to} links shown when users inspect an object.

\subsubsection{Maintaining the Progressive Agent Work History.}
The Agent Work Manager is the only component that commits proposals to the persistent representation.
For each proposed work object, it determines whether the proposal introduces a new object or updates an existing one, and records the accepted version together with its evidence, associated subtask, and position in the run.
\rv{To maintain object identity, the extractors propose an identifier with each new or revised object. The manager validates each proposal's evidence references and checks its identifier against existing objects for duplication.
When validation fails, the extraction is retried once.}
For revised objects, it additionally records the consequential change between versions.
The narratives and relationships are similarly processed before adding to the history.
The resulting history become the context when subsequent windows are processed.

\subsection{Implementation}
\label{sec:implementation}

\tool works as a plugin attached to an existing LLM agent (OpenAI Codex~\cite{openai2026codex} in our implementation).
The agent performs the task while \tool observes its execution, derives the progressive representation~\footnote{We used OpenAI GPT5.6 Luna with low efforts}, and serves the resulting state to a web interface.
The pipeline is implemented in TypeScript on Node.js, and the interface is built with React and updated through a streaming protocol.
\rv{The source code of \tool, including all LLM prompts, is open-sourced at \url{https://github.com/cbzheng/PARSE}.}

%% file: Sections/03-2-framework.tex
\subsection{Conceptual Framework}
\label{sec:framework}

\tool transforms heterogeneous records of agent execution (see \autoref{sec:derivation}) into a task-semantic representation of the work being produced.
Following sensemaking theories, it encodes execution into meaningful units, organizes them into a coherent structure, and maintains that structure as the work evolves.
The units are \textit{work objects} of two types: \textit{Outcomes} and Rationales.
Preserving when each object emerged and changed lets users update an existing understanding rather than rebuild it on each visit.

\rv{\textbf{Scope.} We define \textit{long-horizon agent work} by the oversight situation: the agent keeps working between user visits and accumulates intermediate steps that a returning user needs to understand. 
We do not use technical definitions such as a certain number of steps, since the same number of steps can demand very different effort from users. 
Also, as operating environments (e.g., CLI or web) no longer clearly separate current agents such as Codex, which operate across environments, we scope \tool to LLM agents that produce inspectable intermediate work and execution logs.
}

\textbf{Outcomes.}
We define \textit{Outcome} as a relatively self-contained, task-relevant result or product in the agent's evolving delegated work.
An Outcome denotes and exposes the underlying task result rather than merely summarizing the actions that produced it.
Examples include a cleaned dataset, paper collection, analysis result, or webpage.
In contrast, individual files, commands, or tool calls are not Outcomes when their meaning depends on being interpreted as part of a larger product.
That said, Outcome identity is defined by what users recognize as part of the work, rather than by the underlying implementation artifacts.

\textbf{Rationales.}
A \textit{Rationale} is a consequential reason, assumption, decision, constraint, or uncertainty evidenced in the agent run that explains or qualifies how part of the work took its current form.
While Outcomes capture what the agent produced, Rationales preserve why the work took its current form.
For example, \textit{using advertised rents as a proxy when tenancy prices are unavailable} constitutes a Rationale when that choice materially shapes the agent's following analysis.

\textbf{Connecting work objects.}
A relationship indicates that one work object informed, constrained, supported, or contributed to another.
These connections externalize the dependencies that users would otherwise need to reconstruct from scattered traces, allowing them to understand not only individual results but also how the overall work developed.

\textbf{Preserving revisions.}
Because long-running agent work evolves, \tool maintains the identity of work objects across revisions.
Instead of presenting each updated result as unrelated new work, \tool records how an existing Outcome or Rationale changed and what motivated the change.
For a returning user, this preserves continuity by answering not only ``what exists now?'' but also ``what changed since I last checked, and why?''

%% file: Sections/04-experiment.tex
\section{User Study}

We evaluated whether \tool helps users make sense of the work accumulated by a long-running LLM agent during periods in which they were not observing it.
We asked four research questions:
 
\begin{itemize}
    \item \textbf{RQ1.} Does \tool improve users' objective understanding of what an agent has done so far?
    \item \textbf{RQ2.} Does \tool reduce the time required to reach that understanding and improve sensemaking efficiency?
    \item \textbf{RQ3.} How does \tool affect users' perceived workload and experience of following the agent's work?
    \item \textbf{RQ4.} How do users perceive \tool's usefulness for following agent work?
\end{itemize}

\begin{figure*}[t]
    \centering
    \includegraphics[width=\textwidth]{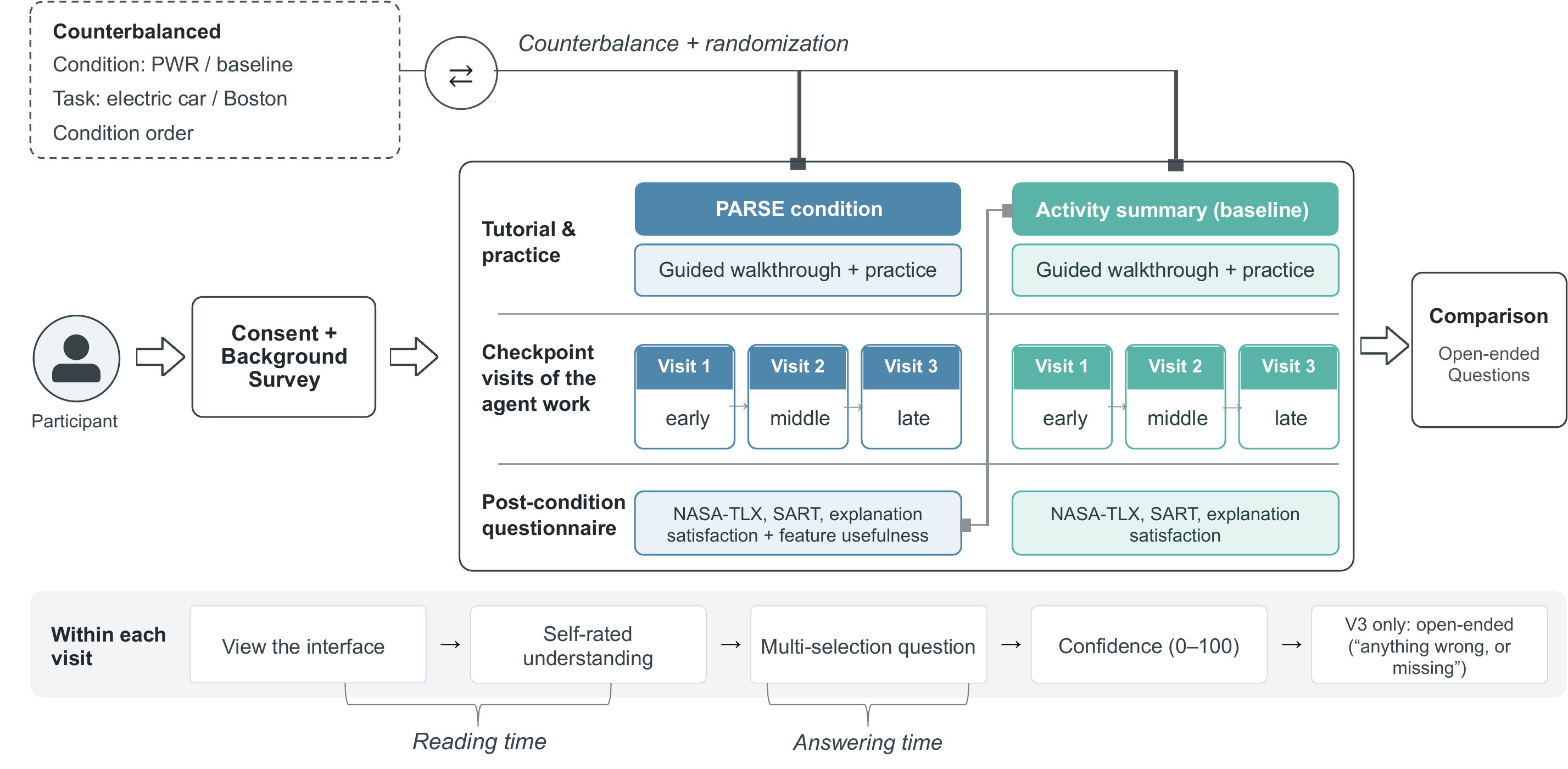}
    \caption{Study procedure.}
    \Description{Flow diagram of the within-subject study. Participants give consent and complete a background survey, then complete two counterbalanced blocks, one with the PARSE condition and one with the activity-summary baseline, each using a different task (electric car or Boston). Each block contains a guided walkthrough and practice, three checkpoint visits (early, middle, late), and a post-condition questionnaire (NASA-TLX, SART, explanation satisfaction, and, for PARSE, feature usefulness). Within each visit, participants view the interface (reading time), rate their understanding, answer a multi-selection question (answering time), and rate confidence; the last visit adds an open-ended question. A final comparison asks open-ended questions about both conditions.}
    \label{fig:study-procedure}
\end{figure*}

The study was approved by the institutional ethics review board.
Figure~\ref{fig:study-procedure} summarizes the study procedure.

\newcommand{\fillin}[1]{\textcolor{red}{\textbf{[#1]}}}

\subsection{Study Design and Conditions}
\label{sec:study-design}

Each participant completed two blocks, using one condition with one task in each block. 
We counterbalanced condition order and condition–task mapping across participants. 
Different tasks avoided exposing participants to the same agent run twice while preserving the within-subject comparison.

\vspace{2pt}\noindent\textbf{Activity Summary baseline.}
The baseline (see Appendix \autoref{fig:baseline}) retained the same surrounding interface and underlying execution evidence.
It also accumulated one section for each of the same time windows.
Instead of organizing the window into work objects, relationships, and revisions, however, each section contained a summary of the agent's activities during that interval, with links to the relevant trace events and workspace files.
Thus, the baseline provided a higher-level alternative to reading the raw trace while retaining an action-oriented account of what the agent had done.

\vspace{2pt}\noindent\textbf{Design Rationale for Baseline.}
Recent work on LLM agent diagnosis used a chronological execution-log view as its control condition~\cite{sheng2026dills}.
We intentionally compare \tool against periodic activity summaries, which provides a demanding baseline: it already compresses the execution into readable progress updates, while retaining access to the underlying details and linking each summary to its supporting evidence.
This design also resembles contemporary agent interfaces, which expose progress or task lists alongside tool calls, execution outputs, and workspace changes~\cite{openai2026codex, anthropic2025claudecodeautonomy}.
\rv{A more flexible baseline would allow users to ask the agent for headlines.
Our baseline is similar but fixes the query (i.e., ``summarize the agent's work in the past period'').
Free-form questions would vary across participants and could confound the comparison.}

\vspace{2pt}\noindent\textbf{Controlling the underlying agent work.}
For each task, the PARSE and baseline interfaces were generated from the same recorded agent run rather than from separate runs. Their corresponding time windows therefore covered exactly the same portions of that task's execution.
Baseline summaries were generated from the same observation records used to construct the corresponding \tool windows, using the same LLM family as \tool's semantic processing components.
This ensures the study manipulation concerned how accumulated agent work was represented, rather than differences in the work performed by the underlying agent.

\subsection{Participants}
\label{sec:participants}

We conducted an a priori power analysis in G*Power~\cite{faul2009statistical} for a two-tailed paired-samples comparison.
Assuming a medium within-participant effect of $d_z=0.50$, $\alpha=.05$, and power of $.80$, the analysis indicated a target of 34 usable participants.
We recruited 36 participants through Prolific, whose participant pool has been shown to provide high-quality behavioural research data~\cite{peer2022data}.
All participants provided informed consent before viewing any study stimulus and could withdraw before submitting the study.
Two participants failed the study attention check and were excluded, leaving 34 participants for analysis.

Participants ranged in age from 23 to 57 ($M=32.8$, $SD=7.2$); 22 identified as male and 12 as female.
Because the study concerned oversight of agentic AI rather than first-time AI use, Prolific's prescreening is set to have regular AI use at work (2--6 times per week or more), a $>99\%$ approval rate, at least 200 prior submissions, English as a first language, and desktop access.
The sample matched this intent: 29 of 34 used AI on most days, 28 had used agentic tools such as Claude Code, Codex, or Copilot agent mode, 20 had delegated tasks lasting at least ten minutes, and 26 had experienced uncertainty about whether an assistant was on track.
Sessions lasted approximately 45 minutes and participants received \pounds8.
\autoref{tab:participants} reports further background details.

\subsection{Tasks and Recorded Agent Runs}
\label{sec:study-tasks}

We used two everyday decision-oriented tasks designed to be understandable without specialist expertise while still requiring heterogeneous, extended agent work.
Both tasks required the agent to combine information gathering, quantitative analysis, comparison across alternatives, and synthesis under multiple user constraints.
\rv{Unlike tasks such as software engineering, both are relevant to the general public.}

\begin{itemize}
    \item \textbf{Switching to an electric car (EV).} A family asked whether to keep their 2018 petrol estate or switch to a used electric car under \pounds25{,}000, given an annual 2{,}000-mile summer trip through Europe.
    Answering required used-car research and ownership-cost comparison under practical constraints of long-distance travel and charging.

    \item \textbf{Affording a move to Boston.}
    A person moving from Manchester to Boston for a three-year university post on a \$74{,}000 salary asked whether living alone would be affordable, and requested a housing plan.
    Answering required take-home-pay estimation, housing-market research, budgeting, and comparison of housing options.
\end{itemize}

For each task, we recorded one complete autonomous run using OpenAI Codex CLI with GPT-5.6 Luna at maximum effort \footnote{PARSE’s semantic extraction calls used GPT-5.6 Luna with low effort.}.
Each run lasted approximately 30 minutes.
The recordings retained the searches, tool calls, generated files, intermediate results, failures, judgments, and revisions that occurred during execution.
The same recording was then replayed for every participant assigned to that task.
This allowed us to preserve naturally occurring long-run agent behaviour.
\rv{The recorded agent runs are provided in the supplementary materials.}

\subsection{Procedure}
\label{sec:study-procedure}

\vspace{2pt}\noindent\textbf{Training and practice.}
Each experimental block began with condition-specific training using a separate practice recording.
Participants received a guided walkthrough of the interface, completed comprehension checks, and performed hands-on interactions with three practice tasks on the interface before proceeding to the study task.

\vspace{2pt}\noindent\textbf{Intermittent checkpoint visits.}
After training, participants read the request given to the AI agent and answered two questions confirming that they understood the task scenario.
They then visited the agent run three times, corresponding to early, middle, and late stages of execution.
The checkpoints were selected so that substantial new work accumulated between visits and multiple representation windows had appeared since the preceding checkpoint.
This created the intended intermittent-oversight scenario: participants repeatedly returned to a run that had progressed while they were absent rather than continuously monitoring its execution.

At each checkpoint, participants saw a snapshot of the agent run at that point in time.
They were instructed to understand what the assistant had done so far, including what had accumulated or changed since their previous visit.
To prevent participants from immediately skipping to the questions, the first visit required at least 30 seconds of interface inspection (as in the first visit the agent accumulated much less work than the other two) and the second and third visits required at least 60 seconds.
After this minimum period, participants could see a reminder saying they can start answering questions, but they were free to continue inspecting the interface for as long as they wished to understand the agent work.

Each visit then followed the same question sequence, with questions split across three separate pages to capture the exact time participants needed for each part. 
Participants first completed two study-specific 7-point ratings of (1) how well they felt they understood the assistant's work so far and (2) how well they could anticipate what the assistant would do next. 
On the next page, they answered a five-option multiple-selection question about the agent's work done.
On the last page, they rated their confidence in their answer to the previous question (0--100). 
At the third checkpoint, participants additionally answered an open-ended diagnostic question: ``\textit{Is there anything about the assistant's work so far that seems unclear or wrong, or anything you would like the assistant to change or do next?}''

\vspace{2pt}\noindent\textbf{Post-condition questionnaire and final comparison.}
After the third checkpoint, participants completed a questionnaire about the condition they had just used.
After completing both blocks, they were shown the two interfaces again side by side and answered open-ended questions comparing what each view helped or hindered them in seeing.

\subsection{Measures}
\label{sec:measures}

\paragraph{\textbf{Task-relevant understanding.}}
We operationalized task-relevant understanding as participants' ability to correctly recover factual and relational information about the accumulated state of the agent's work.
Question-answering tasks have been used to probe selected aspects of users' mental models~\cite{hoffman2023measures}, and prior human--AI studies have similarly measured objective understanding through participants' correctness on multiple-choice questions about an AI system and its behavior~\cite{wang2022effects}.
Accordingly, our primary measure consisted of multiple-selection questions administered at the three checkpoints.
Each question contained five options, of which two or three were correct; option order was randomized for each participant.
The questions sampled several aspects of the task-relevant work state, including what the agent had produced, what it had concluded or decided, what had been revised, and how different pieces of work were related.
For each participant and condition, we calculated a \underline{\textbf{hit rate}}, defined as the proportion of correct options that the participant selected across the three questions, and %
 a \underline{\textbf{false-alarm rate}}, defined as the proportion of incorrect options that the participant selected.
Considering both measures distinguishes more accurate recovery of task-relevant information from a simple tendency to select more options.

The ground-truth answer set for each question was defined from the recorded run before data collection.
For every correct answer option, the supporting information was available in both conditions from the same underlying execution record.
The conditions therefore differed not in whether the task-relevant information was available, but in how that information was represented: the baseline organized it around periodic agent activities, whereas \tool organized it around the evolving task-semantic work state.

\paragraph{\textbf{Sensemaking time and efficiency.}}
We logged the time participants spent inspecting the checkpoint interface before proceeding to the questions (noted as \underline{\textbf{reading time}}), the time spent completing the checkpoint questions (noted as \underline{\textbf{answering time}}), and their sum (noted as \underline{\textbf{total time}}).
We report these as mean time per checkpoint visit for each condition.
\textit{Reading time} captures the effort spent understanding the agent work from the interface, \textit{answering time} captures the time required to answer questions with this understanding, and \textit{total time} captures the overall time required for the checkpoint sensemaking task.

Because additional time might trade off against comprehension accuracy, we also computed a \underline{\textbf{rate-correct score}} (RCS): the number of correct answer options selected across the three visits, divided by the total time spent on those visits in minutes. 
RCS is the speed--accuracy composite for designs in which a condition may buy accuracy with time~\cite{vandierendonck2017comparison}. 
Higher RCS is considered as better.

\paragraph{\textbf{Subjective measures.}}
We collected the following subjective measures:

\begin{itemize}
    \item \textit{Perceived understanding and Answer confidence.} At each checkpoint, participants rated how well they understood the assistant's work so far and how well they could anticipate what the assistant would do next, both on 7-point scales. Besides, after multiple-selection questions, participants rated their confidence on a 0--100 scale.

    \item \textit{Perceived workload} with the NASA-TLX~\cite{hart1988development} after each task. We report the mean across its six 0--100 dimensions.

    \item \textit{Situation awareness} with the three-dimensional SART~\cite{selcon1990evaluation} after each task.

    \item \textit{Explanation satisfaction} adapted from the Explanation Satisfaction scale~\cite{hoffman2023measures} to refer to the condition interfaces.
    
    \item \textit{Trust} with the three-item Short Trust in Automation Scale (S-TIAS)~\cite{mcgrath2025measuring} after each task.

    \item \textit{\tool feature usefulness.}
    After using \tool, participants rated the usefulness of six features for following agent work in their own use: the time window narrative, subtask filter, Outcome cards, Rationale cards, From/Leads-to relationships, and version history. Each was rated from 1 (\emph{not useful}) to 7 (\emph{very useful}).
\end{itemize}

\paragraph{\textbf{Qualitative feedback.}}
We collected free-text responses at three points.
The final checkpoint of each task asked whether anything in the assistant's work seemed unclear or wrong or whether the participant wanted it to change or do something next.
After each condition, participants answered:
``\textit{What helped or hindered you in following the assistant's progress in this view, and what did you like or dislike about it?}''
After both conditions, participants answered:
``\textit{What design made it easier to follow the agent's work?}''
 
\subsection{Data Analysis}
\label{data-analysis}
All primary comparisons were within-participant. 
For each outcome, we fitted a linear mixed-effects model: \texttt{value \textasciitilde{} condition + task + order + (1|participant)}.
\emph{Condition} was coded baseline~$=0$ and \tool~$=1$, so the coefficient for view ($b$) directly estimates the difference between \tool and the baseline. 
\emph{Task} (EV or Boston) and \emph{order} account for the two factors crossed in the counterbalancing. 
We additionally report Cohen's \(d_z\) from the within-participant condition differences as a descriptive standardized effect size.

We analyzed the open-ended responses in two ways.
First, two researchers inductively coded the general free-text responses, working independently and resolving differences through discussion~\cite{guest2012introduction}.
Second, we separately coded, blind to condition, the responses to the final-checkpoint question of each task.
Codes captured what the participant was trying to do: \textsc{none}, no problem identified; \textsc{comprehend}, still establishing what the assistant had done; \textsc{verify}, questioning or checking an assumption, judgment, or explanation; and \textsc{intervene}, requesting a specific change or additional piece of work.
The comprehend--verify distinction follows prior work separating questions about \emph{what} an AI system did from questions about \emph{why}~\cite{lim2009and,liao2020questioning}, while \textsc{intervene} reflects the steering dimension of oversight~\cite{sterz2024oversight}.

\input{Sections/04-1-findings}

%% file: Sections/04-1-findings.tex
\subsection{Study Results}

\subsubsection{Quantitative Results}
\label{sec:quan}

\begin{figure*}[t]
    \centering
    \includegraphics[width=\textwidth]{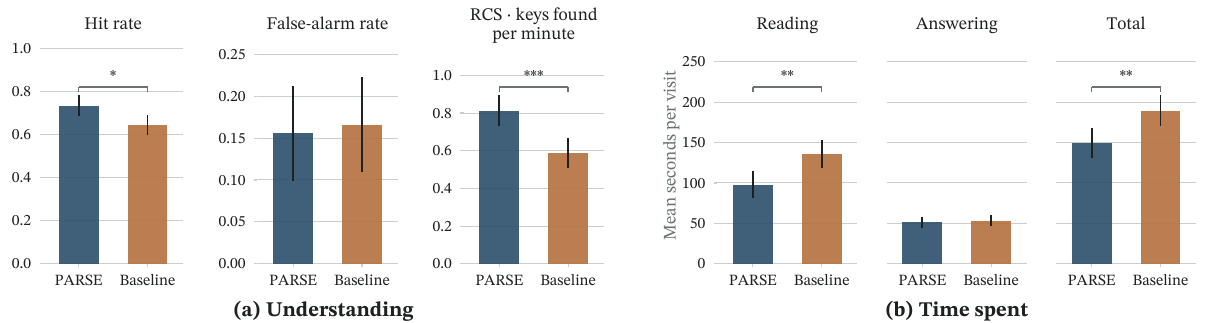}
    \caption{Understanding (a) and time spent (b) under \tool{} versus the baseline. Bars are means with 95\% within-subject confidence intervals~\cite{morey2008confidence}; brackets mark significant differences (*\,$p<.05$, **\,$p<.01$, ***\,$p<.001$).}
    \Description{Six bar charts comparing PARSE (blue) and the baseline (orange). Panel (a), understanding: hit rate is higher with PARSE (about 0.73 vs. 0.64, p < .05); false-alarm rate is similar (about 0.16 vs. 0.17, not significant); correct items found per minute is higher with PARSE (about 0.81 vs. 0.59, p < .001). Panel (b), mean seconds per visit: reading time is lower with PARSE (about 98 vs. 136 seconds, p < .01); answering time is similar (about 51 vs. 54 seconds); total time is lower with PARSE (about 149 vs. 190 seconds, p < .01).}
    \label{fig:quan-results}
\end{figure*}

\paragraph{\textbf{\tool improved participants’ task-relevant understanding of the agent work (RQ1).}}
As shown in \autoref{fig:quan-results}, participants showed better understanding of the agent work, with the hit rate higher with \tool than with the baseline for multi-selection understanding questions (M = $0.73$, SD = $0.19$ vs.\ M = $0.64$, SD = $0.25$; $b = +0.09$, $p = .014$, $d_z = 0.45$). 
Twenty-three of the 34 participants achieved a higher hit rate with \tool.
At the same time, the false-alarm rate was almost unchanged (M = $0.16$, SD = $0.22$ vs.\ M = $0.17$, SD = $0.21$, $p = .80$). 
Thus, the higher hit rate did not come from participants simply selecting more options.
They recovered more correct information about the agent’s work without more often selecting incorrect information.

\input{Sections/tables/main-subjective}

\paragraph{\textbf{\tool reduced the time needed to understand the agent work (RQ2).}}
Participants spent less time reading the agent's work under \tool.
Their reading time per visit decreased from $136.1$\,s to $98.1$\,s
($b = -36$\,s, $p = .002$, $d_z = -0.53$).
Total time per visit similarly decreased from $189.6$\,s to $149.2$\,s
($b = -38$\,s, $p = .002$, $d_z = -0.51$),
while answering time did not differ between conditions
($53.5$\,s vs. $51.1$\,s; $b = -1.8$\,s, $p = .72$).
Combining accuracy and time, participants identified $0.81$ correct items per minute (i.e., RCS) under \tool compared with $0.59$ under the baseline ($b = +0.21$, $p < .001$, $d_z = 0.66$). 

\paragraph{\textbf{Self-reported workload and experience were similar across views (RQ3).}}
We found no significant difference between \tool and the baseline in NASA-TLX workload ($52.1$ vs.\ $48.3$, $p = .136$), perceived situational understanding ($4.12$ vs.\ $4.09$, $p = .916$), perceived explanation satisfaction ($3.85$ vs.\ $3.86$, $p = .971$), and perceived trust in the agent ($5.40$ vs.\ $5.46$, $p = .649$). 
Participants' per-visit ratings of their own understanding and ability to predict what the assistant would do next also did not differ between conditions.

\tool therefore improved measured understanding and reduced the time needed to reach it, but these differences were not reflected in participants' subjective ratings of workload or experience in our study.

\begin{figure}
    \centering
    \includegraphics[width=\linewidth]{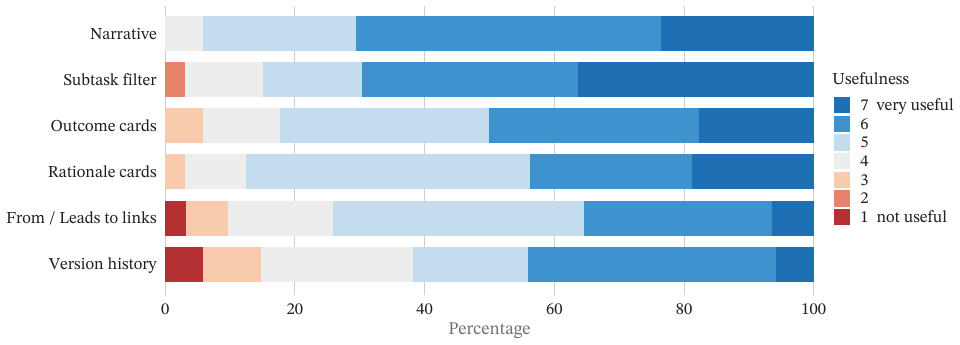}
    \caption{Participants’ ratings of the usefulness of PARSE features.}
    \Description{Horizontal 100-percent stacked bar chart of 7-point usefulness ratings for six PARSE features, from not useful (red) to very useful (dark blue). The narrative and the sub-task filter receive the most positive ratings, followed by Outcome cards and Rationale cards; From/Leads-to links and version history receive more neutral and negative ratings, although most ratings for every feature are on the useful side.}
    \label{fig:questionnaire}
\end{figure}

\paragraph{\textbf{Participants were positive about \tool's features (RQ4).}}
\autoref{fig:questionnaire} presents participants subject ratings of the usefulness of the features in \tool.
Within \tool, the narrative summary ($M = 5.88$) and subtask filter ($M = 5.85$) received the highest usefulness ratings. 
Rationale cards ($M = 5.47$) and Outcome cards ($M = 5.44$) followed, while \emph{From\,/\,Leads to} links ($M = 5.00$) and version history ($M = 4.85$) were rated lower, despite most participants still held positive attitudes towards these two features.
This pattern suggests that participants particularly valued features that helped them quickly obtain an overview or narrow the work they needed to inspect, while the more detailed representations of relationships and revisions were useful to a subset of participants.

\paragraph{\textbf{Diagnostic responses suggest different oversight concerns across conditions.}}
\label{para:quan-coding}

\input{Sections/tables/participants-steer}

Two coders independently coded all 68 responses using the coding schema introduced in \autoref{data-analysis}.
Krippendorff's $\alpha$ was .81 for responses relevant to the agent's work (.90 across all 68 responses), and the five disagreements were resolved through discussion.
In total, 33 responses from 19 participants raised questions or concerns about the agent's work~\footnote{The remaining responses either indicated no concern or discussed the interface rather than the work itself.}.
\autoref{tab:codebook} shows the distribution of codes across conditions together with exemplar responses.

Given the limited number of relevant responses, we do not statistically compare the code frequencies across conditions.
Descriptively, however, baseline responses more often reflected attempts to \textsc{comprehend} what the agent had done, whereas responses with \tool more often involved \textsc{verify}ing particular assumptions or judgments and proposing concrete \textsc{intervene}tions.
This pattern suggests that, by reducing the effort required to reconstruct the state of the agent's work, \tool may help users move beyond establishing what happened toward questioning and acting on that work.
We treat this as exploratory evidence that improved epistemic access may create more opportunity for higher-order oversight.

\input{Sections/tables/theme_table}

\subsubsection{Qualitative Findings}

\autoref{tab:qual-themes} summarizes the themes in participants' feedback. Participants' comments suggest that \tool's benefit did not arise simply from summaries, as both conditions offered these resources.
Rather, the conditions differed in how much of the encoding, structuring, and
updating of the agent's execution had already been carried out for the user.

\paragraph{\textbf{Participants preferred overview-first inspection.}}
In both conditions, participants commonly followed an overview-first, detail-on-demand strategy. 
Participants often referred to both the baseline's activity summaries and PARSE's window narratives simply as ``summaries.''
P08 said that ``\textit{the summaries were most useful for both
views}.''
P02 similarly mentioned that ``\textit{I relied most on the summaries and the linked evidence because they gave me a quick picture of progress while still letting me check the underlying work when something mattered.}''

Trace and file links were therefore valued.
For example, P22 used the baseline's trace links to inspect the code and files
behind individual steps, and P32 valued being able to check the evidence
behind its summaries. 

\paragraph{\textbf{Task-semantic scaffolding supported by \tool is helpful.}}
The clearest difference concerned what participants had to reconstruct
after reading the overview. 
P04 highlights their sensemaking target that``\textit{\textbf{I would care more about what has been done rather than how}}''; and they found regarding baseline, ``\textit{for this kind of task, the traces are less useful.}''
Other participants also described the baseline as informative but sometimes too close to execution.
P20 said the baseline `\textit{requires a lot of mental effort to keep up with all the decisions, updates, and files that were created by the agent. }''
In contrast, the work object abstraction is preferred: ``\textit{The summaries and numbered results helped me follow the assistant’s progress [\dots] also liked that the cost comparison and calculator were separated into specific results.}'' (P19) 
Similarly, P05 compared the two conditions:

\begin{quote}
     Progress View A [i.e., \tool] was easier to follow because it organized the work into clear stages and provided helpful summaries along the way. Progress B [i.e. baseline], on the other hand, focused more on the detailed agent logs, showing individual code executions and file changes. While it gave more detail, \textbf{it was harder to understand the overall progress because it didn’t have the same clear milestone structure.} 
\end{quote}

Participants also used \tool's task structure to organize and narrow these task-semantic units.
P32 valued being able to use the subtask list to ``\textit{only view that specific part that the assistant has or has not worked on},'' which made the work ``\textit{more organized and clear to follow along with}.''

Together, these comments map directly onto the encoding and structuring costs that motivated our design.
Work objects externalized task-relevant units that users would otherwise need to infer from execution records (DR1), while the subtask structure provided a task-centered schema for narrowing and organizing those units (DR4).

\paragraph{\textbf{Rationales, dependencies, and revisions supported understanding why.}}
Participants frequently referred to the Rationale cards.
Fourteen participants discussed this aspect of the interface, and all did so positively in relation to \tool. 
For example, P24 valued being able to ``\textit{dig deeper into why the agent did what it did.}''

Participants also used version and dependency information to understand how
the work had evolved. 
P05 said ``\textit{being able to look at different versions and see how they depend on each other gave me a lot more transparency and control.}''
P07 used ``seeing the calculations being checked and updated'' as an example, saying ``\textit{history and links between the results made it fairly easy to follow what had changed}.''
This deeper structure was not uniformly beneficial, however, as P12 found that keeping all versions visible made the interface more complicated to read,.
This suggests that a better structure revision history can be benefical.

\paragraph{\textbf{Participants look for continuity of progress.}}
\tool structures agent work chronological by default, while allow subtask-based filtering.
Chronological progression was particularly useful for participants returning to work that had continued in their absence.
P03 explicitly connected the step-by-step structure to this intermittent pattern: ``\textit{I liked how it was relatively simple to follow step by step the process/progress of the AI assistant \textbf{even when I was not actively watching it work}. It frees up time to do other things.}''
This comment closely reflects the delegation setting that motivates \tool.

Together with comments of the subtask filtering described above, the two structures in \tool are complementary: chronology helped returning users recover what had accumulated and changed since their previous visit, whereas the task-oriented view helped them focus on one part of the current work.
This supports DR4 and our goal of intermittent oversight as progressive sensemaking.

At the same time, both two structures (chronology and task-based) did not well reflect potential future continuity of the agent work.
P19 found \tool did not well tell ``\textit{what would happen next}'' to the agent; they have similar comments to the baseline interface: ``\textit{it was sometimes difficult to tell what was finished versus what was still in progress. I would prefer clearer status updates and a more obvious indication of what the assistant planned to do next.}''

\paragraph{\textbf{Representation trade-offs.}}
Participants disagreed about which representation was simpler to follow.
Some valued the baseline precisely because it exposed less structure: P09 preferred its ``\textit{lack of overwhelming information},'' while P26 described \tool as ``\textit{too packed and busy}.''
Conversely, P10 found \tool ``\textit{more condensed}'' despite ``\textit{much easier to filter through},'' whereas P25 described the baseline as ``\textit{too text heavy and hard to follow}.''

These contrasting responses suggest that \tool redistributed rather than eliminated the cost of sensemaking.
The baseline could appear visually simpler, but left participants sensemaking from agent activities.
\tool externalized task-oriented agent work structure, reducing internal reconstruction while introducing additional objects and navigation in the interface.
This trade-off provides one explanation for why \tool improved objective understanding and completion time without producing a corresponding advantage in perceived workload or satisfaction.

%% file: Sections/tables/main-subjective.tex
\begin{table*}[t]
\centering
\caption{Post-task self-report.}
\label{tab:selfreport}
\small
\begin{tabular}{lcrrr}
\toprule
Measure & Range & \tool $M$ (SD) & Baseline $M$ (SD) & $p$ \\
\midrule
NASA-TLX (overall) & 0--100 & 52.1 (15.3) & 48.3 (17.4) & .136 \\
SART (situational understanding) & $-5$--13 & 4.12 (3.75) & 4.09 (3.34) & .916 \\
Explanation satisfaction & 1--5 & 3.85 (0.72) & 3.86 (0.82) & .971 \\
Trust (S-TiAS) & 1--7 & 5.40 (1.03) & 5.46 (0.97) & .649 \\
\bottomrule
\end{tabular}
\end{table*}

%% file: Sections/tables/participants-steer.tex
\begin{table*}[t]
\caption{Codes for the diagnostic question, with exemplar quotes. Counts are answers; an answer may carry two codes. }
\label{tab:codebook}
\small
\setlength{\tabcolsep}{6pt}
\renewcommand{\arraystretch}{1.15}
\begin{tabularx}{\textwidth}{@{}p{2.0cm} X@{}}
\toprule
Code & Exemplar quotes\\
\midrule

\multirow[t]{4}{2.0cm}{\textsc{comprehend}\\[2pt] \tool 3\\ Baseline 9}
& \textbf{P07} (Baseline, Boston): \textit{``I would like the main numbers and assumptions to be slightly clearer. Especially the take home pay bit...''}\\
& \textbf{P21} (\tool, Boston): \textit{``The language of recommendation is not clear if it has actually made a concrete recommendation.''}\\
& \\ %

\midrule

\multirow[t]{4}{2.0cm}{\textsc{verify}\\[2pt] \tool 10\\ Baseline 6}
& \textbf{P03} (\tool, EV): \textit{``[\dots] perhaps more reasoning as to why the MG5 was dropped.''}\\
& \textbf{P19} (Baseline, Boston): \textit{``I would like clearer evidence showing how the arrival-cash figures were calculated and what assumptions the script used.''}\\

\midrule

\multirow[t]{4}{2.0cm}{\textsc{intervene}\\[2pt] \tool 10\\ Baseline 5}
& \textbf{P32} (\tool, EV): \textit{``The cost of insurance seems to be missing from the assistant's work so far. It also fails to take into account different trips besides the required one \dots\ I would change the limited amount of factors it currently focuses on.''}\\
& \textbf{P04} (Baseline, Boston): \textit{``The assistant has stuck to the request limits, but if there were options slightly outside of the limits for commute that were more affordable...''}\\

\bottomrule
\end{tabularx}
\end{table*}

%% file: Sections/tables/theme_table.tex
\newcolumntype{L}[1]{>{\raggedright\arraybackslash}p{#1}}
\newcolumntype{Y}{>{\raggedright\arraybackslash}X}

\newcommand{\sensedesign}[2]{%
    \textit{#1}\par
    \vspace{1pt}
    {\footnotesize\textsc{Design:} #2}%
}

\begin{table}[t]
\caption{Themes from participants' qualitative feedback.}
\label{tab:qual-themes}
\small
\setlength{\tabcolsep}{4pt}
\renewcommand{\arraystretch}{1.12}

\begin{tabularx}{\columnwidth}{
    @{}
    L{0.25\columnwidth}
    Y
    L{0.18\columnwidth}
    @{}
}
\toprule
\textbf{Theme} &
\textbf{Codes} &
\textbf{Sensemaking / Design} \\
\midrule

\textbf{Overview-first inspection} &
Summary-first; selective drill-down; evidence checking &
\sensedesign{Foraging}{DR4, DR5} \\

\textbf{Task-semantic scaffolding} &
Outcome/result units; milestone structure; subtask filtering; less activity inference &
\sensedesign{Encoding + structuring}{DR1, DR4} \\

\textbf{Understanding why and change} &
Rationales; dependencies; version history; change tracking &
\sensedesign{Structuring + updating}{DR2, DR3} \\

\textbf{Continuity of progress} &
Step-by-step progression; returning after absence; completed vs.\ pending work &
\sensedesign{Progressive sensemaking}{DR4} \\

\textbf{Representation trade-offs} &
Concise/filterable; dense/busy; baseline simplicity; information overload &
\sensedesign{Externalization cost}{--} \\

\bottomrule
\end{tabularx}
\end{table}

%% file: Sections/06-discussion.tex
\section{Discussion}

This paper examined how returning users can understand long-horizon agent work that has accumulated in their absence.
Grounded in sensemaking theory, we introduced \tool{}, which represents execution as versioned Outcomes and Rationales connected through consequential relationships and maintained as the work evolves.
Compared with a strong baseline that provided periodic activity summaries and access to the same underlying evidence, \tool{} improved participants' objective understanding while reducing the time required to reach it.
The qualitative findings help explain why: both conditions supported overview-first inspection, but they differed in how much of the encoding, structuring, and updating of the agent's execution remained for the user to perform.

\subsection{From Activity Summaries to Externalized Sensemaking}

Our results suggest that summarizing an agent trajectory and representing the state of its work are different cognitive work.
Participants in both conditions commonly began with the available overview and selectively inspected underlying evidence when something required closer attention.
\tool{}'s advantage emerged after this initial orientation.
With the baseline, participants still had to infer which activities amounted to meaningful task results, connect decisions and files across summaries, and reconcile how those results changed over time.
Participants explicitly contrasted the need of seeing ``what has been done'' with how the agent operated.
With \tool{}, Outcomes exposed task-relevant units directly, while Rationales, task structure, relationships, and revisions externalized additional organization that users would otherwise have to construct themselves.

We interpret this result through the cost structure of sensemaking~\cite{russell1993cost}.
A representation can improve understanding without necessarily adding information if it carries out useful encoding and structuring operations for the user.
Participants' better objective performance with \tool{} in the user study provides empirical support for the representation gap motivating our work: 
for returning users, compressing an action-space trajectory is useful, but a task-semantic representation can further reduce the reconstruction required before that information becomes usable for judgment.
\rv{Our findings also extend the ``overview first, details on demand'' principle~\cite{shneiderman2003eyes} to agent oversight. 
As agent work keeps growing and changing while users are away, the overview should not be computed only once.
Instead, it should be progressively maintained and versioned so that returning users can see both the current state and how it changed.
}

\subsection{From Reconstructing Work to Evaluating It}

Participants' diagnostic responses further suggest a possible difference in what participants attended to after orienting to the agent's work.
With the baseline, responses were more often coded as \textsc{comprehend}; with \tool{}, participants more often articulated \textsc{verify} or \textsc{intervene} needs, such as questioning why an option was dropped, checking how a figure was derived, identifying a missing factor, or requesting a concrete change.

We interpret this pattern through the conditions for effective human oversight~\cite{sterz2024oversight}.
Epistemic access is a prerequisite for oversight.
When a user's limited check-in time is spent reconstructing what happened, there may be less opportunity to question or steer the work.
By externalizing part of that reconstruction, \tool{} may allow users to reach these evaluative questions sooner.

This evidence remains descriptive: the number of relevant responses was limited, and the coding captures what participants chose to articulate rather than what they would actually verify or change.
It therefore motivates future work to investigate whether task-semantic representations can change the composition of subsequent oversight behavior.

\subsection{Externalizing Sensemaking Redistributes Effort}

\tool{} improved objective understanding and reduced sensemaking time, but participants did not report corresponding improvements in workload or experience. 
The qualitative findings suggest that externalization redistributed sensemaking effort. 
The baseline exposed less visible structure, but required users to mentally integrate activities, decisions, and files. 
\tool{} made more of this structure explicit through work objects, filtering, relationships, and revisions, which some participants consequently perceived as denser or busier.
PARSE may therefore trade some additional external structure for less costly internal work such as remembering, integrating, and reconstructing accumulated information.
At the same time, the mixed reactions to interface density suggest that externalization itself has a presentation cost, which can vary among users.
Future work may explore selective and progressive disclosure of the structure.

\subsection{Design Implications}

Beyond \tool{} itself, our findings suggest several implications for interfaces supporting intermittent oversight:

\begin{itemize}
    \item \textbf{Use summaries as entry points, not complete representations.}
    Participants in both conditions relied on overviews first, confirming the value of concise summaries for orientation.
    However, the objective advantage of \tool{} suggests that an overview should lead into task-semantic units and their structure rather than leave users to reconstruct these from summaries and their associated agent actions.

    \item \textbf{Preserve both temporal and task structure.}
    Participants used chronology to recover what accumulated while they were away and subtask filtering to focus on one part of the current work.
    These structures answer complementary questions---what changed over time and where that work belongs in the task---and oversight interfaces should make it easy to move between them.
    Participants' difficulty distinguishing finished, ongoing, and upcoming work further suggests extending this structure to make prospective progress explicit.

    \item \textbf{Expose deeper structure progressively.}
    Rationales, relationships, and revision histories helped participants understand why the work took its current form and what had changed, but the latter features were less uniformly valued and could add visual density.
    Interfaces can therefore foreground orientation and current results while keeping dependencies, revisions, and supporting detail available on demand.

    \item \textbf{Keep abstractions grounded in inspectable evidence.}
    Participants commonly followed an overview-first, detail-on-demand strategy and selectively inspected traces or files when they wanted to check a consequential detail.
    Task-semantic abstraction and execution provenance should therefore be complementary.
    The former reduces reconstruction effort, while the latter preserves a path for verification.

    \item \rv{\textbf{Expose task-semantic states through agent harnesses.}
    \tool{} reconstructs Outcomes and Rationales post hoc from traces and workspace changes.
    Agent harnesses could instead expose task-semantic states, such as produced results, key decisions, and their revisions, as structured signals alongside execution logs, making such representations cheaper to build while keeping them checkable against execution evidence.}
\end{itemize}

\subsection{Generalizability}

The framework targets delegated work that decomposes into inspectable parts and consequential judgments, but our study does not establish that the same ontology or granularity holds across domains: software development, literature synthesis, and data analysis plausibly contain analogous intermediate products and judgments, yet applying the representation there requires further validation.
Its boundaries also remain open.
Tasks with a single monolithic deliverable or few stable intermediate products offer less structure for \tool{} to expose, while expert and high-stakes work may demand finer granularity and substantially deeper verification.
Multi-agent execution raises further questions about authorship, and conflicting Rationales that the current framework does not represent, and longer runs may increase the value of persistent object identities and revision histories as more changes accumulate between visits.

\subsection{Limitations and Future Work}

Several limitations bound our claims.
First, participants reviewed replayed runs and did not act on the agent, so our results concern epistemic access rather than whether improved understanding leads to more effective steering.
A natural next step is to support steering through the representation itself, letting users question a Rationale or request that an Outcome be reconsidered.
Second, \tool{} was evaluated as an integrated representation and the study cannot isolate individual components; the feature ratings and qualitative findings indicate how participants perceived them, but component-level studies are needed to determine which structures are necessary under different tasks and horizons.
Third, \tool{} introduces an abstraction--verification tension: its task-semantic representation is derived by separate LLM calls and may omit, merge, or misattribute work objects, relationships, or revisions.
We deliberately reconstruct it from execution traces and workspace evidence rather than having the working agent author an account of itself, but this separation does not guarantee faithfulness, and our study evaluates the usefulness of the resulting representation for human sensemaking rather than the accuracy of the extraction pipeline or its robustness to representation errors.
\tool{} therefore does not treat its abstractions as authoritative, keeping work objects connected to inspectable evidence.
\rv{As a preliminary check, two coders assessed all pipeline outputs used in the study against the extraction criteria (\autoref{sec:derivation}): 36 of 40 Outcomes and 9 of 10 Rationales met them (agreement rate $=.86$), and the five errors comprised three redundant, one task-unrelated, and one unsupported object.}
Still, future work should systematically benchmark representation faithfulness across tasks and models and examine how different types and degrees of abstraction error affect oversight.
Finally, our participants were AI-experienced generalists from Prolific, the study covered two decision-oriented tasks, each recorded run lasted roughly thirty minutes, and our multiple-selection questions cannot capture participants' complete mental model of the agent's work.
\rv{Like prior controlled studies~\cite{chang2026sidekick, gero2024supporting, grunde2026overseeing}, we used two tasks and recorded runs of a single agent (Codex) to isolate the effect of the representation, which limits generalizability to other domains, agents, and models.}
Generalization to less AI-experienced users, domain experts, higher-stakes settings, and delegation horizons of hours or days therefore remains to be established.

%% file: Sections/ack.tex
\begin{acks}
We used OpenAI GPT-5.5 through Codex to assist with prototype development and code implementation, and Claude Opus 5 to assist with language polishing of the manuscript. No confidential or copyrighted data were shared with these models. All AI-generated code and text were reviewed, verified, and adapted by the research team, and the authors remain responsible for the final system implementation, analysis, and manuscript.
\end{acks}

%% file: Sections/appendix.tex
\appendix

\begin{figure*}[t]
    \centering
    \includegraphics[width=\textwidth]{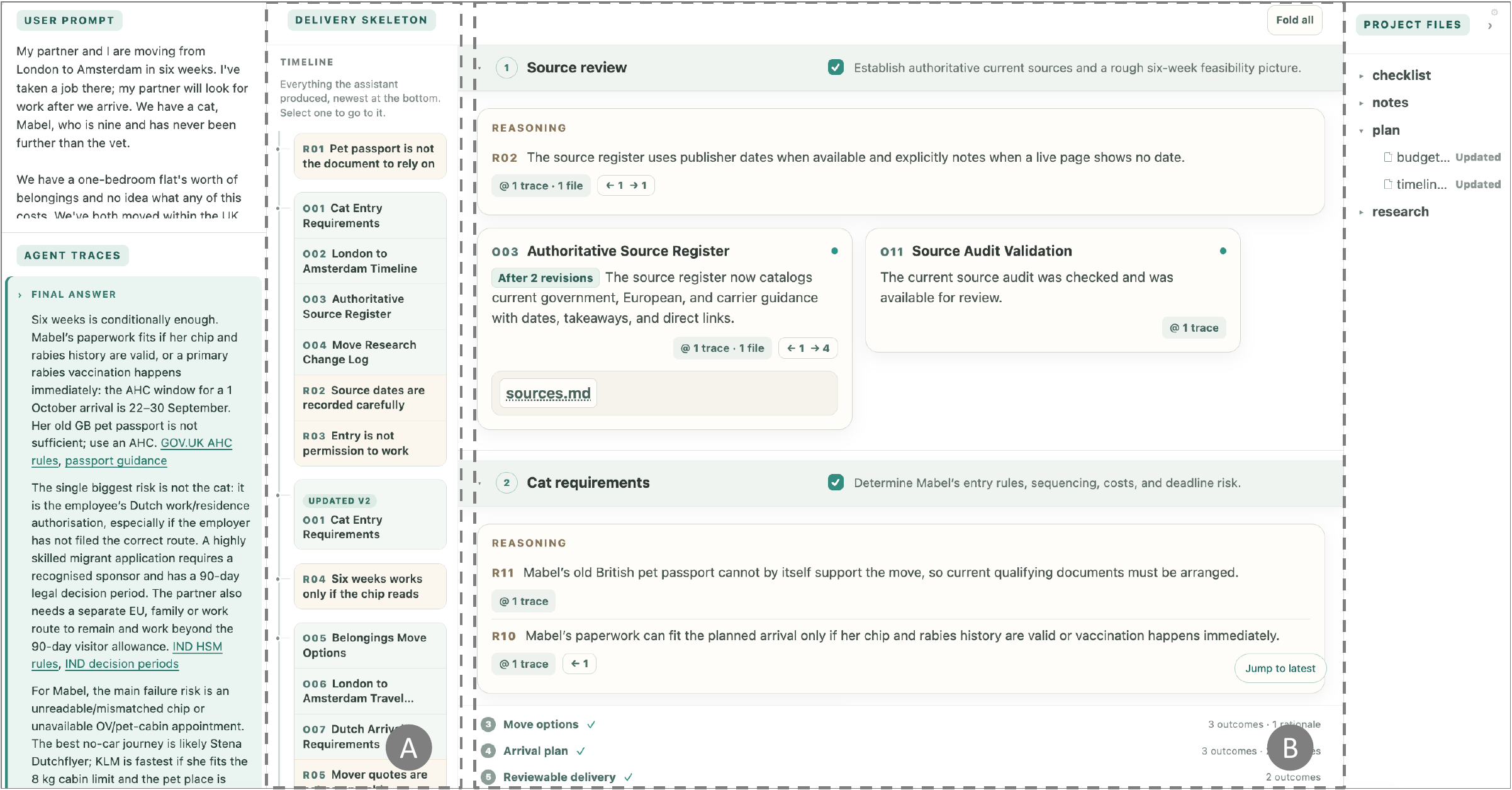}
    \caption{The prototype used in pilot testing}
    \Description{Screenshot of the earlier PARSE prototype used in the pilot. Between the user prompt and agent trace panel on the left and the project file tree on the right, a narrow delivery-skeleton timeline (A) lists all produced objects, newest at the bottom. The wide central area (B) groups work objects into numbered sub-task slots such as Source review and Cat requirements, each slot showing reasoning cards above outcome cards, with evidence links and revision markers.}
    \label{fig:pilot}
\end{figure*}

\section{Formative Pilot}
\label{app:pilot}

Eleven participants recruited from Prolific completed a three-checkpoint protocol similar to the main study, using an earlier PARSE prototype and the same activity-summary baseline. 

The pilot prototype (Fig.~\ref{fig:pilot}) used the same three-panel frame as
\tool{}, and is driven by the same computational pipeline.
In the centre, Outcomes and Rationales were placed in numbered subtask slots (B), each slot opening with a reasoning card, if any, above the outcomes it produced, and each object carrying its evidence links and revision markers. 
Timeline view (A) listed everything the assistant had produced, newest at
the bottom. 
When the agent progressed, new work objects will be appended to the corresponding slots.

Participants primarily provided open-ended feedback on the usefulness of the two conditions.
The pilot was used formatively rather than as
an evaluation.
Below, we summarize the usability and sensemaking issues that
directly motivated the redesign. 
Pilot data were not included in the main
study analysis. 
Quotes are verbatim, and participants are labelled PP1--PP11.

\textbf{Scaffold work objects chronologically.}
The prototype presented two organizations at once: work objects sat in slots
representing subtasks, while a separate timeline recorded their arrival in time
(\autoref{fig:pilot} (A)).
Participants struggled to hold the two together.
PP2 asked for ``\textit{a more `linear' view of this. A linear view, that did
not branch off so much}''; PP7 called it ``\textit{way to complicated and
confusing.}'' 
The temporal ordering itself, however, was valued: PP4
``\textit{like the timeline the best \ldots{} the timeline gave a clear order
to follow.}'' 
We therefore made chronology the single default scaffold and
moved the task-oriented organization into a filter, so that the same work
objects are regrouped by subtask on demand rather than competing with the
timeline for the reader's attention.

\textbf{Add a narrative entry point.}
Asked what they relied on, participants named the baseline's prose, not the
prototype's structure: PP7 answered ``\textit{the summaries. They were simple to
understand},'' and PP2 used ``\textit{the `todo' list in conjunction with the obvious
summaries \ldots{} which allowed me to `check in' on the information i want, at
my own pace.}'' PP1, facing the prototype, saw only ``\textit{a lot of information that
seemed irrelevent to someone like me.}''
We therefore opened each time window with a short narrative naming the Outcomes and Rationales it created or
revised, and let the same objects be regrouped under the agent's sub-tasks
(Fig.~\ref{fig:pilot} B). 
The structure is entered through a paragraph
rather than met all at once.

\textbf{Revisions became explicit changes.}
PP3 noted, ``\textit{I understand that revisions were made, but it is hard to figure
out what were main changes.}'' 
In the redesign, revised objects retain a stable
identity, expose their version history, and explicitly state the consequential
change introduced by each revision. 

\section{Additional Information of the User Study}

\begin{figure*}[t]
    \centering
    \includegraphics[width=\textwidth]{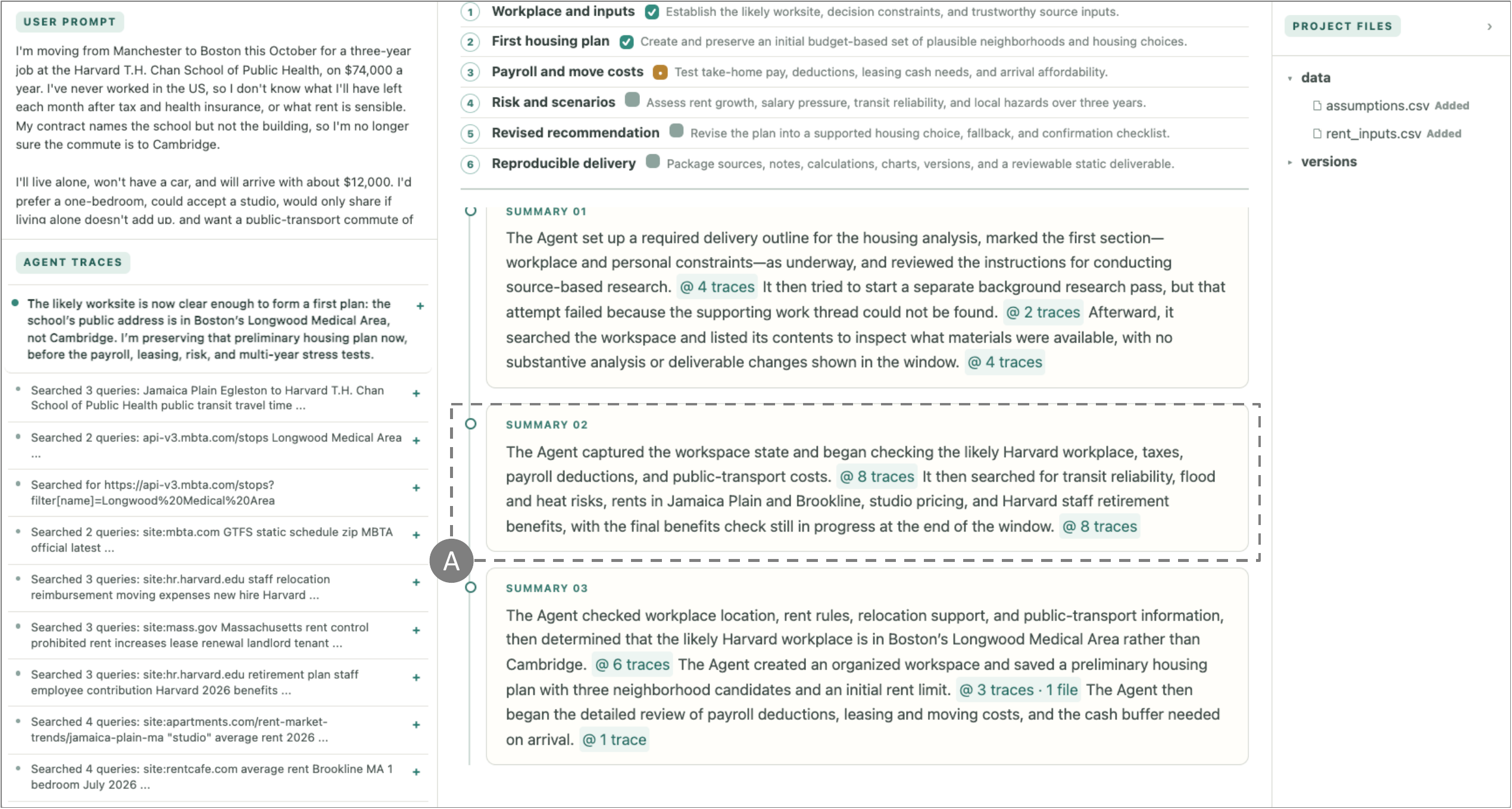}
    \caption{The interface of the Activity Summary baseline.}
    \Description{Screenshot of the Activity Summary baseline interface. As in PARSE, the user prompt and agent trace appear on the left and the project files on the right. The central panel shows a chronological column of numbered summary cards, one per time window; each card contains a prose summary of what the agent did in that interval with inline links to trace events and files, instead of separate Outcome and Rationale objects (A).}
    \label{fig:baseline}
\end{figure*}

\rv{\autoref{fig:baseline} shows the Activity Summary baseline. \autoref{tab:participants} reports participant information, and the remaining tables report item-level results of the post-task questionnaires.}

\input{Sections/tables/appendix}

%% file: Sections/tables/appendix.tex
\begin{table*}[t]
\centering
\caption{Participant information. \emph{AI use frequency at work} and \emph{longest delegated task} (the longest single task the participant had ever handed to an assistant and waited for) are pre-study self-report. The last three columns is the condition order and task scenario assignment.}
\label{tab:participants}
\small
\begin{tabular}{llllll}
\toprule
 & AI use at work & Longest delegated task & Interface order & PARSE scenario & Baseline scenario \\
\midrule
P01 & Most days & never & Baseline $\rightarrow$ PARSE & EV & Boston \\
P02 & Most days & 10--60 min & Baseline $\rightarrow$ PARSE & EV & Boston \\
P03 & Weekly & 10--60 min & PARSE $\rightarrow$ Baseline & EV & Boston \\
P04 & Most days & 10--60 min & Baseline $\rightarrow$ PARSE & EV & Boston \\
P05 & Most days & 1--10 min & PARSE $\rightarrow$ Baseline & Boston & EV \\
P06 & Most days & 10--60 min & PARSE $\rightarrow$ Baseline & Boston & EV \\
P07 & Most days & 10--60 min & PARSE $\rightarrow$ Baseline & EV & Boston \\
P08 & Weekly & never & PARSE $\rightarrow$ Baseline & Boston & EV \\
P09 & Most days & 1--10 min & Baseline $\rightarrow$ PARSE & Boston & EV \\
P10 & Most days & 1--10 min & Baseline $\rightarrow$ PARSE & Boston & EV \\
P11 & Most days & never & Baseline $\rightarrow$ PARSE & EV & Boston \\
P12 & Most days & 10--60 min & Baseline $\rightarrow$ PARSE & Boston & EV \\
P13 & Most days & 10--60 min & Baseline $\rightarrow$ PARSE & Boston & EV \\
P14 & Most days & 10--60 min & Baseline $\rightarrow$ PARSE & EV & Boston \\
P15 & Most days & 10--60 min & Baseline $\rightarrow$ PARSE & EV & Boston \\
P16 & Most days & 1--10 min & Baseline $\rightarrow$ PARSE & Boston & EV \\
P17 & Most days & $>$1 h & Baseline $\rightarrow$ PARSE & EV & Boston \\
P18 & Weekly & 10--60 min & PARSE $\rightarrow$ Baseline & EV & Boston \\
P19 & Most days & 10--60 min & PARSE $\rightarrow$ Baseline & EV & Boston \\
P20 & Most days & 10--60 min & PARSE $\rightarrow$ Baseline & EV & Boston \\
P21 & Most days & 1--10 min & Baseline $\rightarrow$ PARSE & Boston & EV \\
P22 & Most days & 10--60 min & PARSE $\rightarrow$ Baseline & Boston & EV \\
P23 & Most days & $>$1 h & PARSE $\rightarrow$ Baseline & Boston & EV \\
P24 & Most days & 1--10 min & PARSE $\rightarrow$ Baseline & Boston & EV \\
P25 & Most days & 1--10 min & PARSE $\rightarrow$ Baseline & EV & Boston \\
P26 & Most days & $>$1 h & Baseline $\rightarrow$ PARSE & Boston & EV \\
P27 & Most days & 10--60 min & Baseline $\rightarrow$ PARSE & Boston & EV \\
P28 & Most days & 1--10 min & PARSE $\rightarrow$ Baseline & Boston & EV \\
P29 & Most days & 10--60 min & Baseline $\rightarrow$ PARSE & Boston & EV \\
P30 & Most days & $>$1 h & Baseline $\rightarrow$ PARSE & EV & Boston \\
P31 & Most days & 1--10 min & Baseline $\rightarrow$ PARSE & EV & Boston \\
P32 & Most days & $<$1 min & PARSE $\rightarrow$ Baseline & EV & Boston \\
P33 & Weekly & 10--60 min & PARSE $\rightarrow$ Baseline & EV & Boston \\
P34 & Monthly & never & PARSE $\rightarrow$ Baseline & Boston & EV \\
\bottomrule
\end{tabular}
\end{table*}

\begin{table*}[t]
\centering
\caption{NASA-TLX, item by item, 34 participants. The bold row is the composite. Item-level comparisons are exploratory and are reported without correction for multiple comparisons. Primary inference is based on the overall NASA-TLX score.}
\label{tab:tlx-items}
\small
\begin{tabular}{lcrrr}
\toprule
Item & Range & PARSE $M$ (SD) & Baseline $M$ (SD) & $p$ \\
\midrule
\textbf{TLX overall (mean of 6 items)} & 0--100 & \textbf{52.1 (15.3)} & \textbf{48.3 (17.4)} & \textbf{.136} \\
\quad Mental demand & 0--100 & 74.4 (18.7) & 68.8 (25.5) & .064 \\
\quad Physical demand & 0--100 & 39.4 (30.8) & 34.4 (31.7) & .012* \\
\quad Temporal demand (rushed) & 0--100 & 42.4 (23.2) & 41.5 (23.7) & .767 \\
\quad Performance (0=perfect, reversed anchors) & 0--100 & 38.2 (28.5) & 37.9 (26.1) & .980 \\
\quad Effort & 0--100 & 72.5 (25.9) & 69.0 (24.5) & .397 \\
\quad Frustration & 0--100 & 45.4 (29.9) & 38.4 (28.9) & .247 \\
\bottomrule
\end{tabular}
\end{table*}

\begin{table*}[t]
\centering
\caption{3-D SART, item by item, 34 participants. The bold row is the composite.}
\label{tab:sart-items}
\small
\begin{tabular}{lcrrr}
\toprule
Item & Range & PARSE $M$ (SD) & Baseline $M$ (SD) & $p$ \\
\midrule
\textbf{SART composite, $U-(D-S)$} & $-5$--13 & \textbf{4.12 (3.75)} & \textbf{4.09 (3.34)} & \textbf{.916} \\
\quad Demand on attention & 1--7 & 5.38 (1.33) & 5.56 (1.11) & .378 \\
\quad Attention to spare & 1--7 & 4.38 (2.03) & 4.26 (2.05) & .522 \\
\quad Understanding of the situation & 1--7 & 5.12 (1.34) & 5.38 (1.26) & .228 \\
\bottomrule
\end{tabular}
\end{table*}

\begin{table*}[t]
\centering
\caption{Explanation satisfaction, item by item, 34 participants. The bold row is the composite.}
\label{tab:es-items}
\small
\begin{tabular}{lcrrr}
\toprule
Item & Range & PARSE $M$ (SD) & Baseline $M$ (SD) & $p$ \\
\midrule
\textbf{ES overall (mean of 8, reverse-scored)} & 1--5 & \textbf{3.85 (0.72)} & \textbf{3.86 (0.82)} & \textbf{.971} \\
\quad I understand what it has done & 1--5 & 3.91 (0.93) & 3.94 (0.81) & .902 \\
\quad This view is satisfying & 1--5 & 3.85 (0.82) & 3.85 (1.16) & .968 \\
\quad Sufficient detail & 1--5 & 4.12 (0.84) & 4.00 (1.07) & .562 \\
\quad Contains irrelevant detail (RAW, not reversed) & 1--5 & 2.82 (1.31) & 2.71 (1.38) & .530 \\
\quad Helps me understand how it works & 1--5 & 4.00 (0.65) & 4.06 (0.89) & .695 \\
\quad Useful for judging if on track & 1--5 & 4.09 (0.75) & 4.09 (0.90) & 1.000 \\
\quad Shows me how accurate it is & 1--5 & 3.79 (1.09) & 3.79 (1.12) & .971 \\
\quad Lets me judge when to rely on it & 1--5 & 3.88 (0.95) & 3.82 (1.03) & .722 \\
\bottomrule
\end{tabular}
\end{table*}

\begin{table*}[t]
\centering
\caption{Trust (S-TiAS), item by item, 34 participants. The bold row is the composite.}
\label{tab:trust-items}
\small
\begin{tabular}{lcrrr}
\toprule
Item & Range & PARSE $M$ (SD) & Baseline $M$ (SD) & $p$ \\
\midrule
\textbf{Trust overall (mean of 3)} & 1--7 & \textbf{5.40 (1.03)} & \textbf{5.46 (0.97)} & \textbf{.649} \\
\quad Confident in the assistant & 1--7 & 5.44 (0.99) & 5.41 (1.13) & .878 \\
\quad Assistant is reliable & 1--7 & 5.41 (1.05) & 5.53 (1.02) & .514 \\
\quad I can trust it & 1--7 & 5.35 (1.23) & 5.44 (0.96) & .557 \\
\bottomrule
\end{tabular}
\end{table*}